\documentclass[letterpaper,journal]{IEEEtran}

\usepackage{preamble}

\newcommand{\name}{Obscura\xspace}

\newcommand{\para}[1]{\noindent\textbf{{#1}}\:}

\newcommand{\ds}{DeepSeekV3-\allowbreak671B-\allowbreak A37B\xspace}
\newcommand{\qwen}{Qwen3-\allowbreak235B-\allowbreak A22B\xspace}

\newcommand{\dsshort}{DeepSeekV3\xspace}
\newcommand{\qwenshort}{Qwen3\xspace}

\definecolor{LoongxBlue}{RGB}{0,60,130}   % deep blue for function/proc names
\definecolor{LoongxGray}{gray}{0.55}      % light gray for comments

\algrenewcommand\textproc[1]{\textcolor{LoongxBlue}{\textsc{#1}}}

\newcommand{\Cmt}[1]{\Statex{\footnotesize\color{LoongxGray}//~#1}}

\begin{document}

\title{Obscura: Reshaping MoE Computation with Hidden Communication}

\author{Heng Xu, Yue Wang, Zhiwei Yu, Zhicheng Xu, Ying Zhou, and Jialong Li%
\thanks{Heng Xu and Yue Wang contributed equally to this work. \textit{(Corresponding author: Jialong Li.)}}%
\thanks{Heng Xu, Ying Zhou, and Jialong Li are with Shenzhen University of Advanced Technology, Shenzhen, China (e-mail: lijialong@suat-sz.edu.cn).}%
\thanks{Yue Wang, Zhicheng Xu, and Zhiwei Yu are with South China University of Technology, Sun Yat-sen University, and Tsinghua University, respectively.}%
}

\markboth{IEEE Transactions on Parallel and Distributed Systems}%
{Xu \MakeLowercase{\textit{et al.}}: Obscura: Reshaping MoE Computation with Hidden Communication}

\maketitle

\begin{abstract}
    Mixture-of-Experts (MoE) systems increasingly optimize token communication and runtime expert rebalancing, yet residual load imbalance across servers can still leave a server-level compute tail on the critical path. We observe that this compute tail often exposes communication bubbles in pipelined MoE execution, creating an opportunity to use hidden communication for cross-server expert replication without extending the critical path. Based on this insight, we present \name, a feedback-driven runtime that derives communication budgets from execution feedback, uses them to rebalance expert computation across servers, and keeps the added communication hidden behind computation. We implement and evaluate \name on 64 H20 GPUs with production-scale MoE workloads. At 64-way expert parallelism, \name improves algorithm bandwidth over MoonEP by up to 19.6\% and reduces complete-prefill time to first token by up to 13.2\%. Deployed in Megatron-LM, \name reduces rank-level skewness by up to 22.4\% and complete training iteration time by 6.0\%. Large-scale simulation further confirms the performance gain under diverse settings.
\end{abstract}


\section{Introduction}\label{sec:intro}

\begin{figure}[t]
    \centering
    \includegraphics[width=\linewidth]{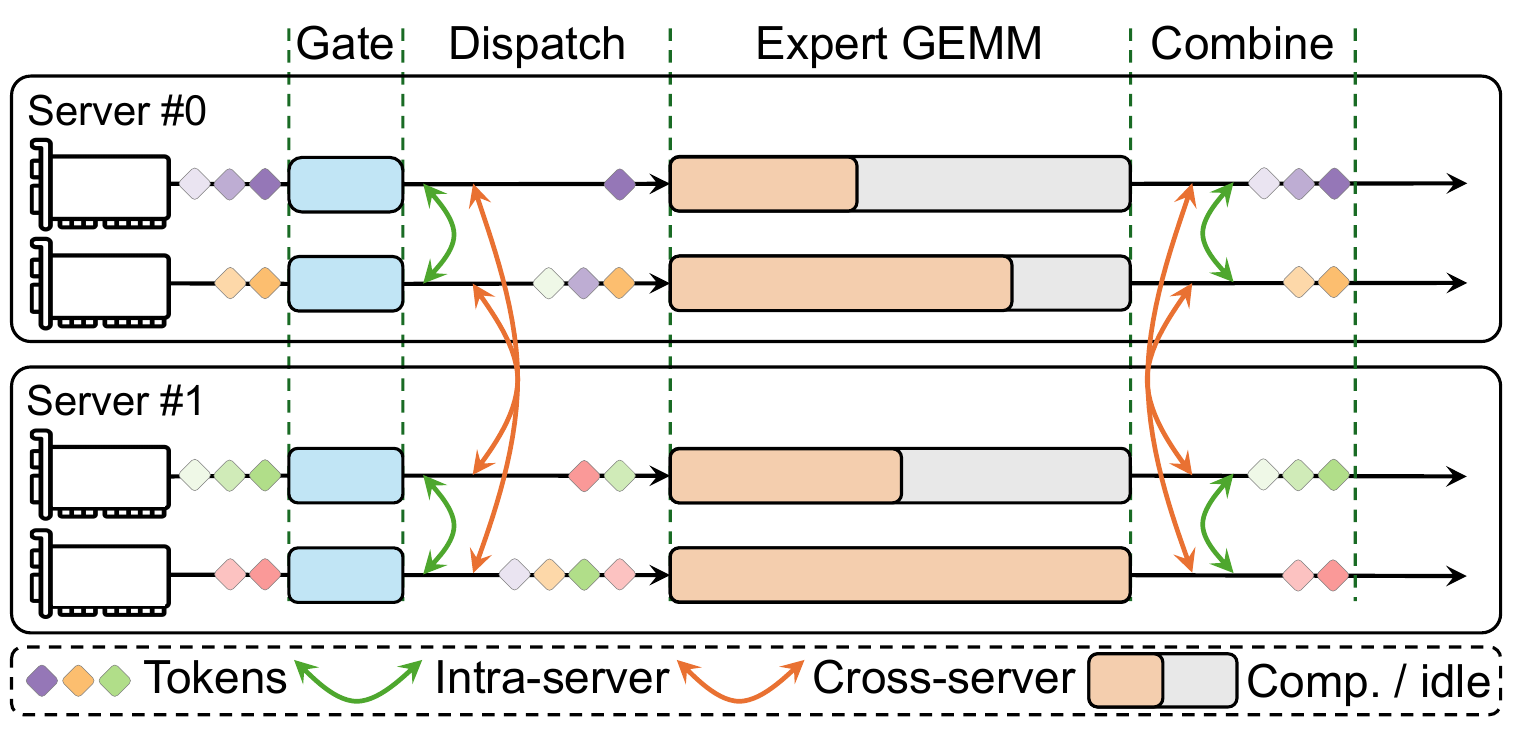}
    \caption{Compute straggler caused by imbalanced expert execution.}
    \label{fig:compute_straggler}
\end{figure}

Mixture-of-Experts (MoE) models scale model capacity by activating only a small subset of experts for each token~\cite{moe,gshard,switch_transformer,deepspeed-moe}. Their dynamic routing, however, often concentrates tokens on a few hot experts, leaving some devices with more computation than others. As illustrated in Fig.~\ref{fig:compute_straggler}, these devices continue computing after others have finished, forming a \emph{compute tail} that delays MoE execution. Meanwhile, substantial effort has gone into optimizing all-to-all communication in expert parallelism (EP), with systems such as DeepEP significantly reducing token communication overhead~\cite{deepep,tutel,lina,fast,epic,ubep}. Yet faster communication does not change which experts are hot or how much computation they receive. Consequently, the \emph{compute tail} can remain on the critical path in practice even after communication has been highly optimized.

% Expert replication provides a natural way to mitigate this imbalance by creating additional instances of hot experts and distributing their computation across devices~\cite{janus,feplb,craft,laer_moe,foremoe,symi}. Existing approaches, such as EPLB~\cite{eplb}, use historical routing demand to determine which experts should be replicated and where these replicas should be placed. Such placement can effectively relieve persistent expert hotspots, but MoE routing varies across layers and executions, so historical demand may not accurately reflect the experts that dominate the current \emph{compute tail}. This motivates more adaptive expert rebalancing that responds to the current routing demand.
Expert replication provides a natural way to mitigate this imbalance by creating additional instances of hot experts and distributing their computation across devices~\cite{janus,feplb,craft,laer_moe,foremoe,symi}. Existing approaches, such as EPLB~\cite{eplb}, use historical routing demand to determine which experts should be replicated and where these replicas should be placed. Such placement can effectively relieve persistent expert hotspots, but MoE routing varies across layers and executions, so historical demand may not accurately reflect the experts that dominate the \emph{compute tail}. This motivates more adaptive expert rebalancing that responds to the current routing demand.
% 1. so historical demand may not accurately reflect the experts that dominate the [current] \emph{compute tail}
% [xxx] is deleted

More recent systems such as MoonEP~\cite{moonep} and UltraEP~\cite{ultraep} take expert replication further by adapting replica placement to the current routing demand. MoonEP focuses on intra-server rebalancing, while UltraEP extends this scope to a larger high-bandwidth domain. Such runtime rebalancing can effectively spread hot-expert computation across nearby GPUs. However, MoE routing creates load imbalance across the entire expert-parallel group, and substantial imbalance can still remain across servers. This leaves a fundamental mismatch between where imbalance arises and where rebalancing can act: even if GPUs within each server are well balanced, the aggregate expert load can still differ substantially across servers. Once intra-server imbalance has been largely removed, further local rebalancing offers diminishing benefit, while the most heavily loaded server continues to determine the global completion time. The remaining bottleneck is therefore a server-level compute tail that local replication cannot eliminate.

Extending runtime rebalancing across servers is a natural next step, but moving expert computation between servers introduces substantial communication. Executing part of an overloaded server's expert work elsewhere requires transferring the corresponding expert state, which can turn a compute bottleneck into a communication bottleneck~\cite{fastermoe,janus,taot,freebalance,flexmoe,balancemoe}. We identify an opportunity in the pipelined execution of modern MoE systems, where computation and communication overlap across microbatches~\cite{pipemoe,schemoe,comet_mlsys}. When communication finishes while imbalanced expert computation is still running, the remaining compute tail leaves communication bubbles that can absorb additional traffic without extending the critical path. This suggests a different way to enable cross-server rebalancing: \emph{use hidden communication to replicate hot experts across servers, redistributing their computation to reduce the compute tail}. Based on this insight, we present \name, which uses these bubbles to create temporary cross-server expert replicas and redirect computation away from overloaded servers. Rather than balancing across servers unconditionally, \name performs such rebalancing only when the added communication can remain hidden and the resulting redistribution shortens the compute tail.

The size of a communication bubble varies with routing and execution conditions. Overcommitting it can replace a compute tail with a communication tail. \name therefore realizes cross-server rebalancing as a feedback-driven control loop. The \emph{Budget Prober} converts recent execution feedback into a communication budget, which the \emph{Replica Planner} spends on replica placements and route redirections that are expected to shorten the compute tail. The plan is then carried out by the \emph{Expert Scheduler}, which maps the admitted transfers onto network paths so that the added communication remains overlapped with computation. Each execution feeds back into the next decision, allowing \name to adapt cross-server rebalancing to the workload and available communication bubbles.
% 1. which maps the admitted transfers onto [available] network paths so that the added communication remains overlapped with computation
% 2. The [resulting] plan is then carried out by the \emph{Expert Scheduler}
% [xxx] is deleted

We evaluate \name on 64 NVIDIA H20 GPUs across eight servers using production-scale DeepSeekV3-671B and Qwen3-235B workloads. We implement \name as a 7.6K-line PyTorch/CUDA extension of DeepEP's high-throughput path~\cite{deepep}, with a GPU-resident control loop and an integrated data plane that coordinates token and expert-state movement over CUDA IPC/NVLink and GPU-initiated IBGDA. We compare against NCCL~\cite{nccl}, DeepEP~\cite{deepep}, MoonEP~\cite{moonep}, and UltraEP~\cite{ultraep}. At EP64, \name improves algorithm bandwidth over MoonEP by 19.6\% for DeepSeekV3 and 12.0\% for Qwen3, while reducing complete-prefill time to first token (TTFT) by 13.2\% and 9.2\%, respectively. We further integrate \name with Megatron-LM~\cite{tp} for Qwen3-30B-A3B continued pretraining, reducing per-layer training latency by up to 9.2\% and complete optimizer-step time by 6.0\%. We complement the prototype with dependency-aware packet-level simulation, where \name outperforms MoonEP by 15.7\% for DeepSeekV3 and 7.8\% for Qwen3 under network dynamics. Cross-validation against our testbed shows that the simulator faithfully reproduces the relative performance of all compared methods, supporting the trends it reports beyond our testbed scale.

This paper makes three contributions:
\begin{itemize}[topsep=0pt, partopsep=0pt, itemsep=0.1em, parsep=0pt]

    \item \textbf{Problem and opportunity.}
    We identify a server-level compute tail that persists after communication optimization and local expert rebalancing, and show that communication bubbles can be used for cross-server replication to reduce this tail.

    \item \textbf{Runtime rebalancing.}
    We present \name, a feedback-driven runtime that converts execution feedback into communication budgets, uses them for cross-server expert rebalancing, and keeps the added communication hidden behind computation.

    \item \textbf{Implementation and validation.}
    We implement \name on 64 NVIDIA H20 GPUs across eight servers, and validate its benefits with production-scale MoE workloads, end-to-end training, and packet-level simulation.
\end{itemize}

\section{Background and Motivation}\label{sec:background}

\begin{figure}[t]
    \centering
    \includegraphics[width=\linewidth]{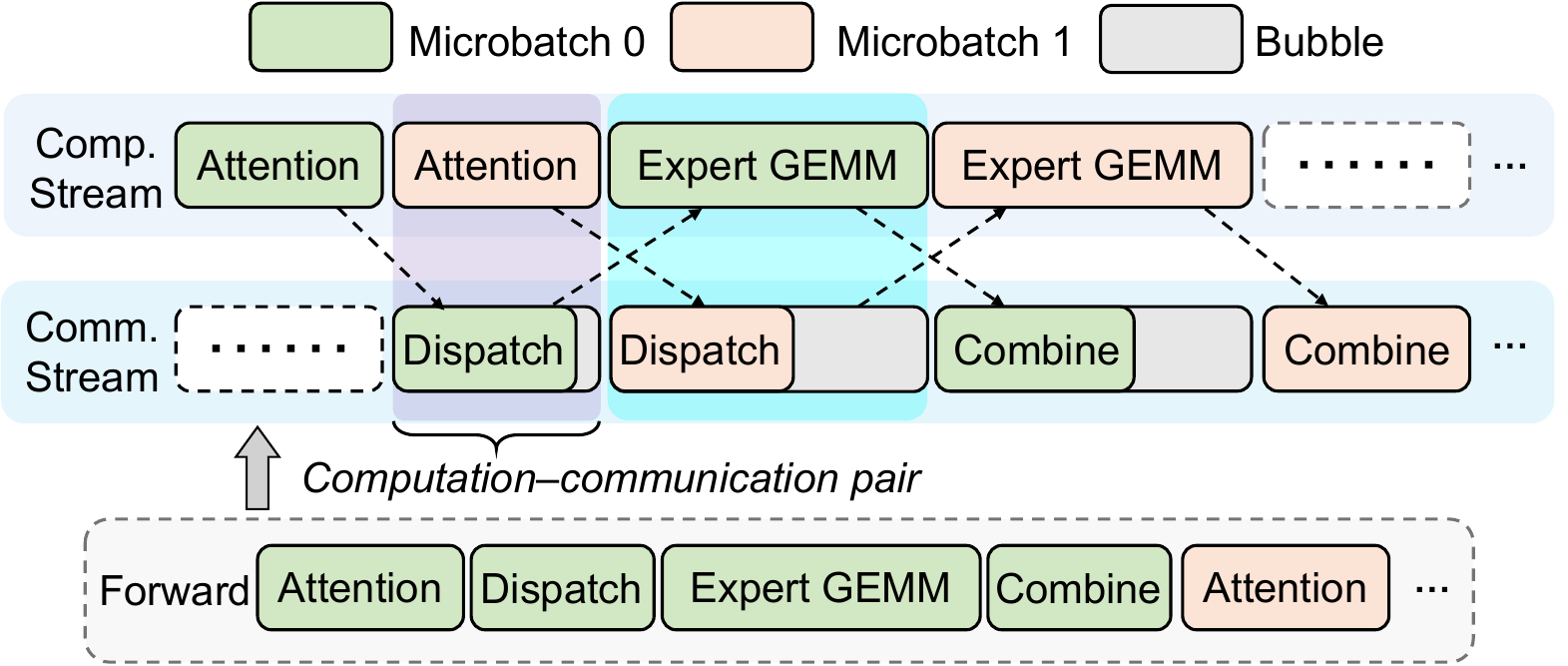}
    \caption{Two-stream execution of an MoE layer with two microbatches in flight.}
    \label{fig:two_stream}
\end{figure}

\begin{figure*}[t]
    \centering
    % The four source PDFs have different natural heights.  The small local
    % \vspace values below align the panel tops; they do not affect page layout.
    \subfloat[]{\begin{minipage}[b]{0.24\textwidth}
        \centering
        \includegraphics[width=\linewidth]{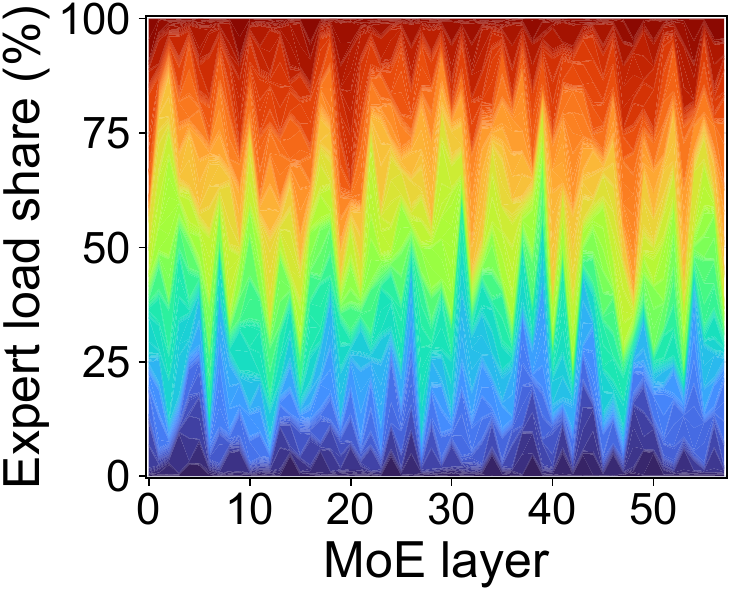}
        \par
        \label{fig:obs_skew}
    \end{minipage}}
    \subfloat[]{\begin{minipage}[b]{0.24\textwidth}
        \centering
        \includegraphics[width=\linewidth]{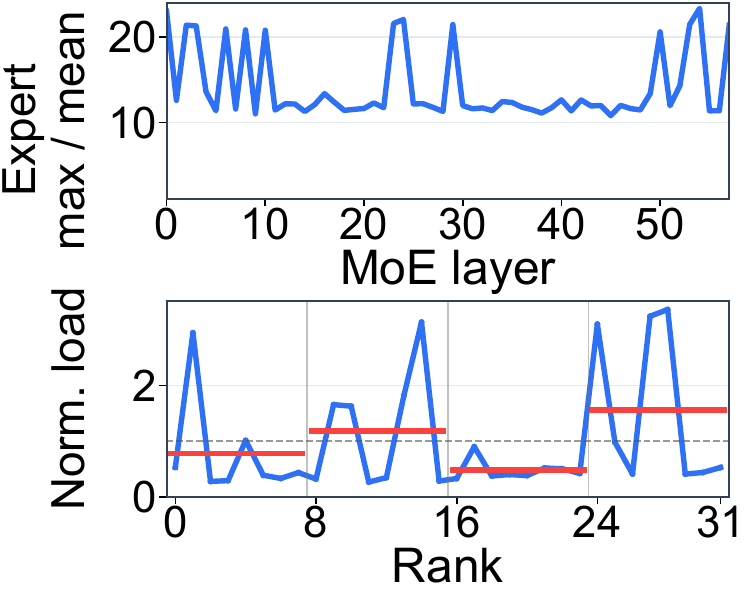}
        \par\vspace{1.7pt}
        \label{fig:obs_server}
    \end{minipage}}
    \subfloat[]{\begin{minipage}[b]{0.24\textwidth}
        \centering
        \includegraphics[width=\linewidth]{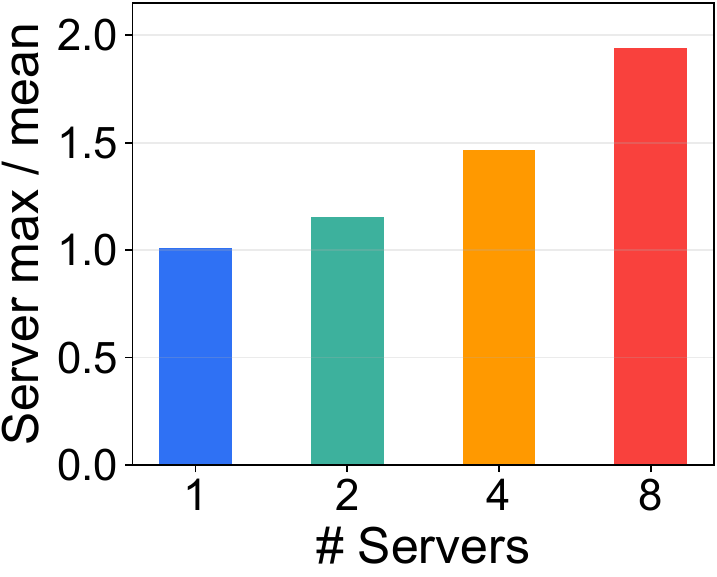}
        \par\vspace{0.6pt}
        \label{fig:obs_3}
    \end{minipage}}
    \subfloat[]{\begin{minipage}[b]{0.24\textwidth}
        \centering
        \includegraphics[width=\linewidth]{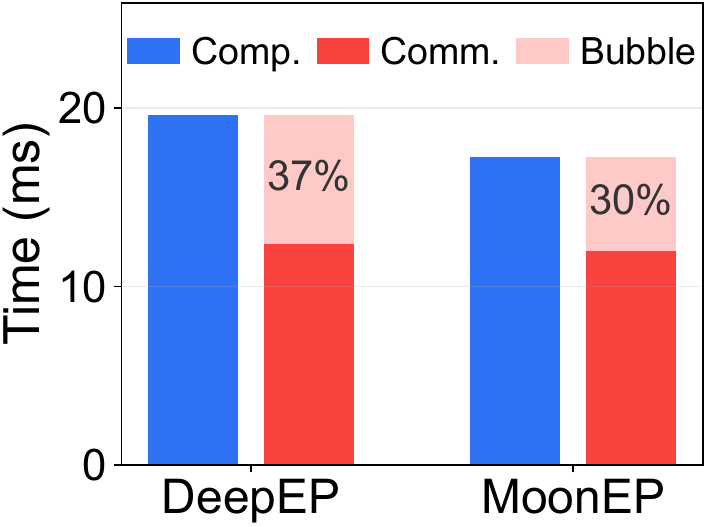}
        \par\vspace{9pt}
        \label{fig:obs_4}
    \end{minipage}}
    \caption{(a) Expert-demand skew, (b) rank- and server-level execution imbalance, (c) server-level imbalance with increasing scale, and (d) communication bubbles after local balancing.}
    \label{fig:motivation_observations}
\end{figure*}

This section describes the MoE execution model and pipeline (Section~\ref{sec:background_execution}), then analyzes the compute imbalance and communication bubbles motivating our design (Section~\ref{sec:observations}).

\subsection{MoE Execution Model}
\label{sec:background_execution}

\para{Logical execution.}
An expert-parallel MoE layer follows a Gate--Dispatch--Expert GEMM--Combine pipeline. The Gate selects a set of logical experts for each token, Dispatch sends the activations to the ranks that execute them, Expert GEMM performs the routed expert computation, and Combine returns the outputs to the token owners. Each selected token--expert pair forms a \emph{route}. The runtime may change where a route physically executes, but must preserve the Gate's logical expert selection. This separation allows computation to be rebalanced without changing the model semantics.

\para{Physical execution.}
The logical routes are mapped onto expert instances placed across GPUs and servers. Dispatch moves activations according to this mapping, after which activations assigned to the same expert are processed together by Expert GEMM. Because expert computation is executed at a finite granularity and may involve padding, computation time depends not only on the total number of routes but also on how they are distributed across experts and ranks. Physical placement therefore determines both token movement and the computation tail across GPUs and servers.

\para{Two-stream execution.}
High-throughput MoE runtimes pipeline computation and communication across microbatches to improve hardware utilization. As illustrated in Fig.~\ref{fig:two_stream}, a compute stream executes Attention and Expert GEMM, while a communication stream executes Dispatch and Combine. The runtime staggers the two microbatches so that communication for one overlaps with computation for the other.

\para{Computation stragglers.}
MoE execution completes only after the slowest participating rank finishes its assigned expert work. Uneven expert demand and physical placement can therefore leave some ranks computing after others have become idle, forming a computation straggler on the critical path. As illustrated in Fig.~\ref{fig:compute_straggler}, this effect can persist even when token communication itself completes early, and the longest remaining expert computation determines when the MoE execution can proceed.

\para{Communication bubbles.}
Two-stream execution does not keep computation and communication equally busy. Their durations vary across layers and workloads, so the communication stream can finish its current work while the overlapping computation is still running, leaving the bubble shown in Fig.~\ref{fig:two_stream}. Such a bubble is particularly useful when computation remains on the critical path, because additional communication placed within this interval can remain hidden behind ongoing computation. This creates an opportunity to reshape physical execution by changing expert placement and redirecting token routes, allowing otherwise idle communication time to help reduce the exposed computation straggler. We refer to overlapping computation and communication intervals as a \emph{computation--communication pair} when describing this execution relationship later.

\subsection{Motivating Analysis}
\label{sec:observations}

The execution model above suggests that load imbalance can create computation stragglers, while pipelined execution may leave communication bubbles. We next quantify how severe these effects are in a real MoE workload and how much imbalance remains beyond server-local balancing. 

We analyze a production prefill trace of DeepSeekV3-671B with routed and shared experts, collected from a 32-GPU deployment and covering all MoE layers. The following measurements examine expert demand, physical execution imbalance, scaling behavior, and residual communication bubbles.

\para{Observation \#1: Expert demand is highly concentrated.}
Expert loads remain strongly skewed across layers. The hottest expert receives more than 10$\times$ the average load in every MoE layer, while the top-16 experts carry 65\% of all routes (Fig.~\ref{fig:obs_skew}). Such persistent hotspots concentrate computation on the ranks hosting them, creating pronounced compute stragglers that delay MoE execution.

\para{Observation \#2: Expert skew creates rank- and server-level execution imbalance.}
Fig.~\ref{fig:obs_server} shows how expert skew translates into imbalanced physical execution. In a representative layer, rank loads range from below 0.5$\times$ to about 3$\times$ the global mean, while server-average loads vary from 0.48$\times$ to 1.56$\times$. This imbalance creates computation stragglers at both levels: local rebalancing can reduce rank-level stragglers, but cannot change the aggregate expert load of each server.

\para{Observation \#3: Server-level execution imbalance worsens with scale.}
As expert parallelism spans more servers, server-level execution imbalance becomes more pronounced. Fig.~\ref{fig:obs_3} shows server max/mean increasing from nearly balanced with one server to 1.94$\times$ with eight servers. This exposes a structural limitation of server-local balancing: it can redistribute work within a server but cannot reduce that server's aggregate expert load, leaving the hottest server on the critical path.

\para{Observation \#4: Local balancing still leaves substantial communication bubbles.}
Fig.~\ref{fig:obs_4} shows that communication often completes before its paired computation, leaving the communication stream idle while computation remains on the critical path. These bubbles account for 37\% of the paired computation duration with DeepEP and still account for 30\% even after MoonEP performs server-local balancing. Thus, reducing local computation imbalance does not fully utilize the available overlap: substantial communication capacity remains hidden behind exposed expert computation.

\para{Design opportunity.}
Persistent expert skew translates into rank- and server-level computation stragglers, while the server-level tail becomes more pronounced as the system scales. Since local balancing cannot change a server's aggregate expert load, further reducing this tail requires moving part of the expert work across servers. Meanwhile, substantial communication bubbles remain during the same execution, providing room for the additional transfers. By using these bubbles to transfer expert replicas and redirect routes, Obscura can reduce the exposed compute tail while keeping the added communication hidden behind ongoing computation.
\section{Design}
\label{sec:design}

In this section, we first overview \name (Section~\ref{sec:design_overview}), and then present the \emph{Budget Prober} (Section~\ref{sec:design_probe}), \emph{Replica Planner} (Section~\ref{sec:design_planner}), and \emph{Expert Scheduler} (Section~\ref{sec:design_scheduler}).

\subsection{Design Overview}
\label{sec:design_overview}

\begin{figure}[t]
    \centering
    \includegraphics[width=\linewidth]{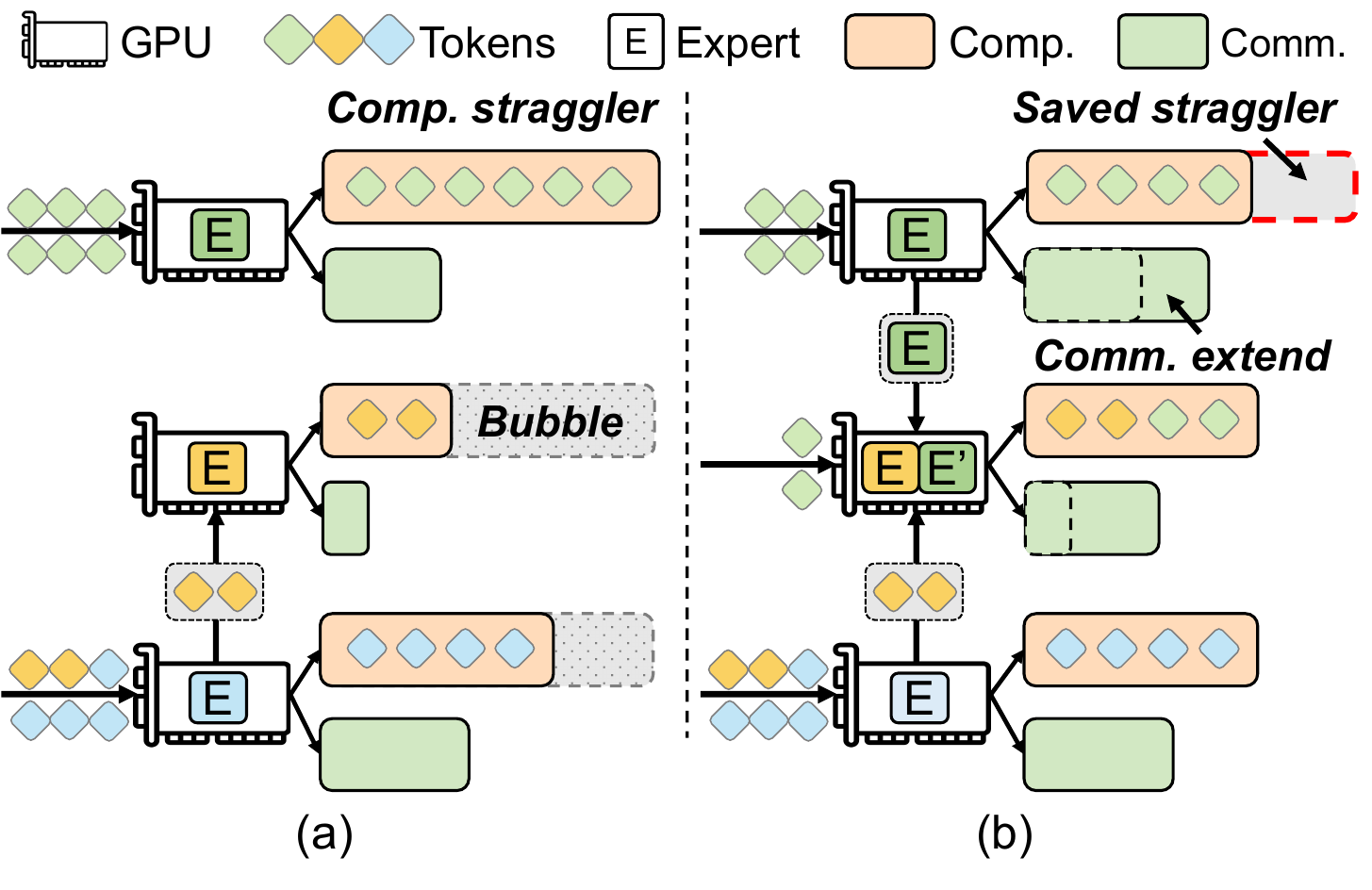}
    \caption{(a) Compute straggler and communication bubble. (b) Obscura reduces the exposed compute tail with hidden communication.}
    \label{fig:design_insight}
\end{figure}

% \para{Intuition.} Fig.~\ref{fig:design_insight} illustrates the central intuition of Obscura. In Fig.~\ref{fig:design_insight}a, uneven expert work leaves the top GPU with a computation straggler, while communication finishes earlier and leaves a communication bubble. In Fig.~\ref{fig:design_insight}b, Obscura places a replica of the straggling expert on the middle GPU and redirects part of its routes to the replica. The original GPU transfers the expert state, while the corresponding tokens are redirected from the bottom GPU to the middle GPU. These transfers extend communication, but remain hidden behind the original computation straggler. Meanwhile, splitting the expert work across the two GPUs shortens the exposed compute tail. Obscura thus turns otherwise idle communication into useful work that reshapes physical execution, deliberately spending hidden communication to remove exposed computation.
\para{Intuition.} Fig.~\ref{fig:design_insight} illustrates the intuition of Obscura. In Fig.~\ref{fig:design_insight}a, uneven expert work leaves the top GPU with a computation straggler, while communication finishes earlier and leaves a communication bubble. In Fig.~\ref{fig:design_insight}b, Obscura places a replica of the straggling expert on the middle GPU and redirects part of its routes to the replica. The original GPU transfers the expert state, while the tokens are redirected from the bottom GPU to the middle GPU. These transfers extend communication, but remain hidden behind the original computation straggler. Meanwhile, splitting the expert work across the two GPUs shortens the exposed compute tail. Obscura thus uses hidden communication to reduce exposed computation.
% 1. Fig.~\ref{fig:design_insight} illustrates the [central] intuition of Obscura.
% 2. The original GPU transfers the expert state, while the [corresponding] tokens are redirected from the bottom GPU to the middle GPU.
% [xxx] is deleted

\para{Challenges.} Realizing this intuition is not straightforward. Obscura must estimate how much communication can be hidden as execution conditions change, decide where to spend this budget without creating a new communication bottleneck, and preserve the planned overlap during execution.

\emph{How much communication can be hidden?} The available communication bubble changes across executions with hardware variability, workload interference, and background traffic, so feedback from an earlier execution can quickly become stale. Obscura must therefore estimate the communication budget for the next execution from recent feedback without interrupting the pipeline.

% \emph{Where should the communication be spent?} Reducing the compute tail requires both transferring expert state and redirecting token traffic. Multiple beneficial replicas may also compete for the same communication resources, so improving computation balance can create a new communication bottleneck. The challenge is to jointly choose replica placements and route redirections that shorten the compute tail while keeping their communication within the available budget.
\emph{Where should the communication be spent?} Reducing the compute tail requires both transferring expert state and redirecting token traffic. Multiple beneficial replicas may compete for the same communication resources, so improving computation balance can create a new communication bottleneck. The challenge is to jointly choose replica placements and route redirections that shorten the compute tail while keeping their communication within the available budget.
% 1. Multiple beneficial replicas may [also] compete for the same communication resources
% [xxx] is deleted

\emph{How can the planned communication remain hidden?} A feasible budget alone does not guarantee that the planned communication remains overlapped during execution. Redirected tokens cannot execute until the corresponding expert state is available, while a separate transfer path can interfere with ongoing computation and communication. The execution must therefore coordinate expert-state transfer, token progress, and expert computation so that the planned overlap is preserved.

\begin{figure}[t]
    \centering
    \includegraphics[width=\linewidth]{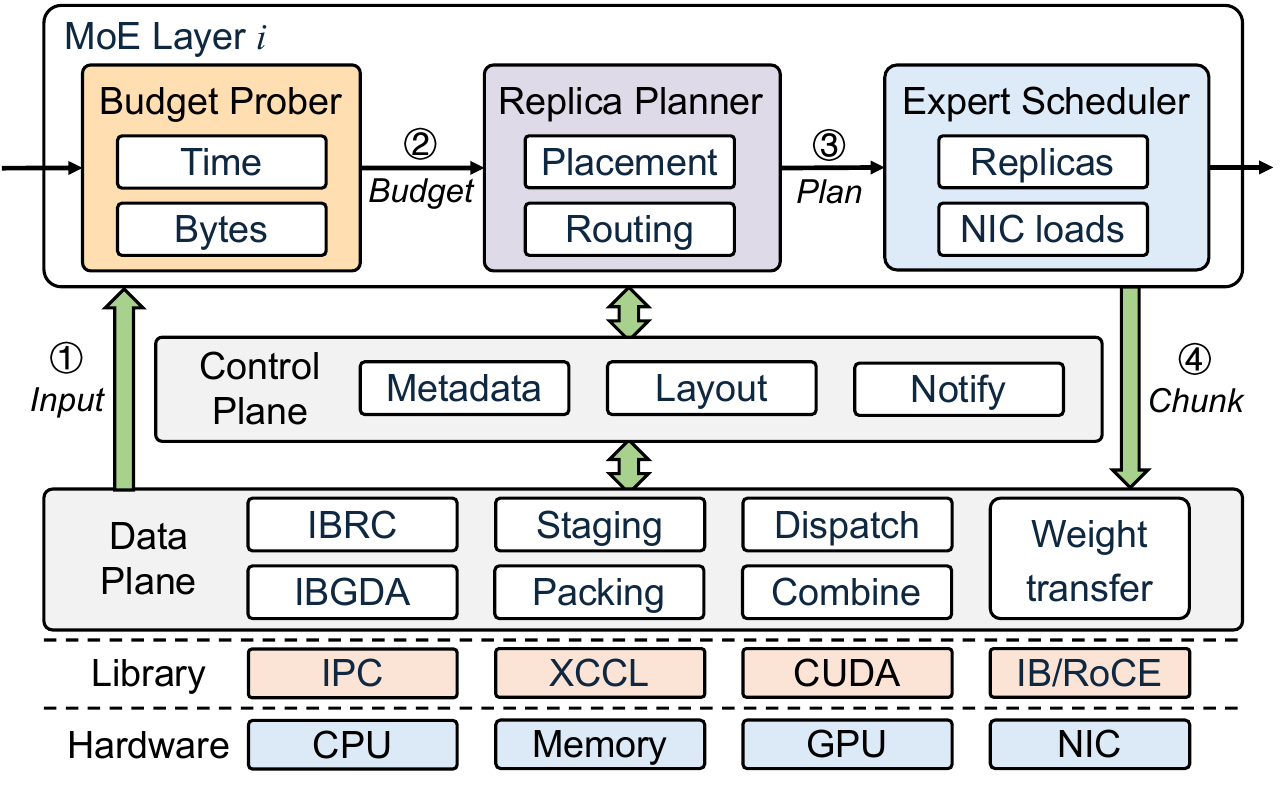}
    \caption{Obscura's feedback-driven workflow.}
    \label{fig:overview_arch}
\end{figure}

\para{\name workflow.}
Obscura addresses the three challenges above through three coordinated components, as shown in Fig.~\ref{fig:overview_arch}. The \emph{Budget Prober} estimates how much communication can be accommodated based on observed computation and communication. The \emph{Replica Planner} combines this budget with the current routing load to select replica placements and route redirections that reduce the compute tail. The \emph{Expert Scheduler} maps the selected transfers onto communication paths while preserving the overlap during execution.

Together, these components form a feedback loop across MoE layers. Measurements from the previous layer determine the communication budget, while the current layer's routing histogram identifies the hot experts. Each layer in turn supplies feedback for the next. Obscura thus adapts where routes execute while preserving the Gate's logical expert selections.

\subsection{Budget Prober}
\label{sec:design_probe}

To determine how much communication can be hidden, the \emph{Budget Prober} estimates how much each rank can send and receive. For each computation--communication pair, the budget represents the total token and expert-state communication that can fit within its overlap. Because the communication bubble can change across executions, these budgets are derived from observed computation and communication rather than fixed in advance. The resulting send and receive budgets bound the cross-server changes considered by the \emph{Replica Planner}.

\begin{figure}[t]
    \centering
    \includegraphics[width=\linewidth]{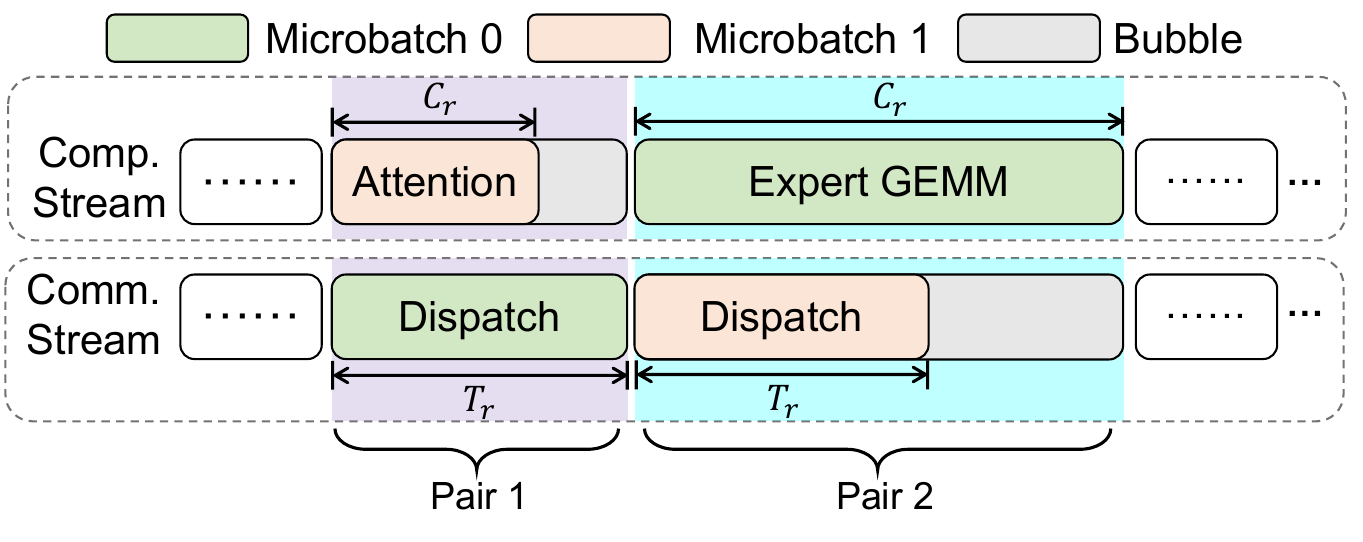}
    \caption{Using execution feedback to estimate the next-layer communication budget.}
    \label{fig:design_measure}
\end{figure}

\para{Pair-level execution feedback.}
To derive the communication budgets, the \emph{Budget Prober} collects feedback from completed computation--communication pairs. As Fig.~\ref{fig:design_measure} shows, for rank $r$, Obscura records the computation duration $C_r$, the communication duration $T_r$, and the corresponding communication volume $B_r$. Because computation completes only when the slowest rank finishes, Obscura uses
\begin{equation}
    C = \max_r C_r
    \label{eq:probe_window}
\end{equation}
as the computation duration of the pair. In contrast, $T_r$ and $B_r$ are retained separately for each rank because traffic volume and effective communication rate may differ across ranks. Different pairs maintain separate feedback because their computation durations can differ. Feedback collected from a pair in the current layer is used to estimate the budget for the corresponding pair in the next layer.

\para{Budget calculation.}
Consider one communication direction of rank $r$; the same calculation applies to both send and receive. The ratio $B_r/T_r$ gives the effective communication rate observed for the completed pair. Because adjacent MoE layers execute close in time, Obscura uses the rate observed in the current layer to estimate how much communication the corresponding pair in the next layer can accommodate.

To keep communication within the paired computation, Obscura uses an overlap factor $\rho\in[0,1]$ and targets a communication duration of $\rho C$, leaving the remaining $(1-\rho)C$ as a safety margin for execution variation. The resulting communication budget is
\begin{equation}
    B'_r = \rho C (B_r/T_r)
    \label{eq:probe_budget}
\end{equation}

Because the budget is derived from the observed computation duration and effective communication rate, it adapts to changes across layers: a longer computation duration or a higher communication rate permits more communication, while a shorter duration or a lower rate reduces the budget. The resulting send and receive budgets are then used by the \emph{Replica Planner} to bound the cross-server changes. Because the estimate is refreshed for every execution, changes in execution conditions are incorporated into subsequent budget updates. Detailed algorithm and CUDA implementation are provided in \hyperref[app:prober]{Appx.~\ref*{app:prober}}.

\subsection{Replica Planner}
\label{sec:design_planner}

The \emph{Replica Planner} decides where the available communication budget should be spent. Given the current routing load and the budgets from the \emph{Budget Prober}, it jointly selects cross-server replica placements and route redirections to reduce the exposed compute tail. A change is retained only if it reduces the compute tail while keeping the resulting communication within the available budgets.

\para{Two-stage planning.}
Cross-server and intra-server rebalancing address different parts of the execution imbalance under different communication constraints. Changing a server's aggregate expert load requires cross-server expert movement and consumes the communication budget, while the remaining imbalance within each server can be reduced over the faster local fabric without consuming additional communication budget. Obscura therefore first uses the available communication budget to reshape aggregate load across servers, and then balances the resulting work among ranks within each server.

\begin{figure}[t]
    \centering
    \includegraphics[width=\linewidth]{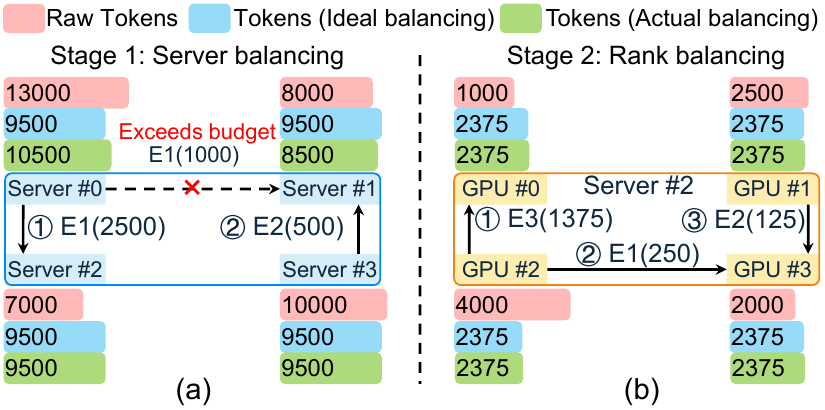}
    \caption{Two-stage rebalancing under the communication budget.}
    \label{fig:planner}
\end{figure}

\para{Cross-server rebalancing.}
The first stage starts from the most loaded server and considers its hottest experts first. For each candidate, the \emph{Replica Planner} considers redirecting some of its routes to a less loaded server. The redirected routes introduce token communication, and executing them at the destination may also require transferring the corresponding expert state. Because the communication budget covers both token and expert-state communication, the redirected token traffic is accounted for first, and the remaining budget limits whether the expert state can be transferred. If the remaining budget is insufficient, the routes keep their original execution placement. As illustrated in Fig.~\ref{fig:planner}a, this process progressively moves routing load toward a more balanced distribution, while the communication budget determines how much cross-server rebalancing can actually be realized.

\para{Intra-server rebalancing.}
After cross-server rebalancing determines the aggregate routing load of each server, the second stage redistributes this work among its ranks. For each server, the \emph{Replica Planner} identifies the most and least loaded ranks, then prioritizes expert instances on the heavier rank whose routes can remove more load from it. It redirects part of these routes to the lighter rank, reusing an existing expert instance when available and creating a local replica when needed. The rank loads are then updated and the process repeats. Fig.~\ref{fig:planner}b shows this process for server~\#2, where several route shifts progressively reduce the load differences among its four ranks. Because all changes remain within the server, this stage does not consume additional communication budget.

Together, the two stages determine where the affected routes execute and which cross-server expert replicas are required. The resulting route placement drives token dispatch, while the required expert transfers are passed to the \emph{Expert Scheduler}, which schedules them across the network while preserving the planned computation--communication overlap. The complete planning algorithm and CUDA implementation are detailed in \hyperref[app:control]{Appx.~\ref*{app:control}}.

\begin{figure}[t]
    \centering
    \includegraphics[width=\linewidth]{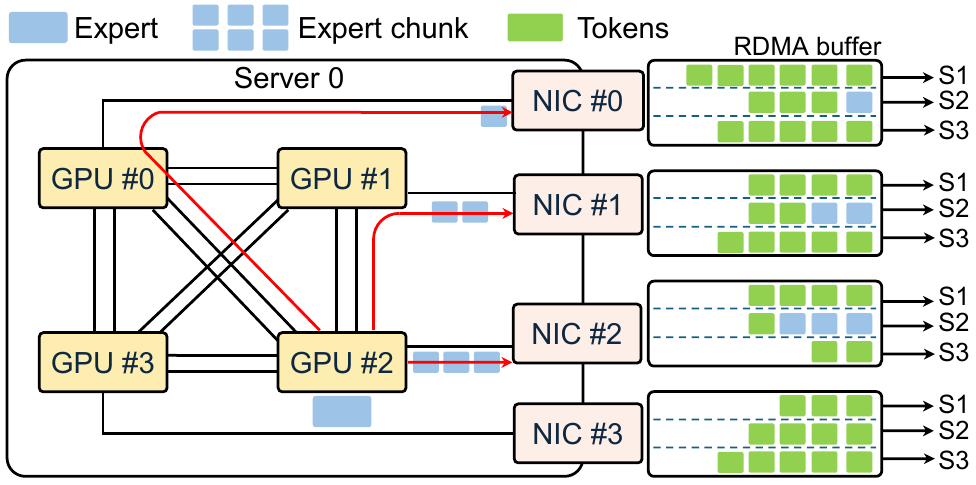}
    \caption{Scheduling expert-state chunks across multiple NICs alongside token traffic.}
    \label{fig:scheduler}
\end{figure}

\subsection{Expert Scheduler}
\label{sec:design_scheduler}

% The \emph{Replica Planner} determines which expert states need to move, while the \emph{Expert Scheduler} determines how these transfers use the network. Although the selected transfers fit within the available communication budgets, concentrating them on a busy network path can still create a bottleneck and break the planned computation--communication overlap. The Scheduler therefore distributes each expert transfer across multiple paths according to their remaining communication budgets.
The \emph{Replica Planner} determines which expert states need to move, while the \emph{Expert Scheduler} determines how these transfers use the network. Although the selected transfers fit within the available communication budgets, concentrating them on a busy network path can still create a bottleneck and break the planned computation--communication overlap. The Scheduler therefore distributes expert transfer across multiple paths according to their remaining communication budgets.
% 1. The Scheduler therefore distributes [each] expert transfer across multiple paths according to their remaining communication budgets.
% [xxx] is deleted

\para{Chunk-level scheduling.}
Obscura divides each expert state into fixed-size chunks and schedules them independently across multiple network paths. Fig.~\ref{fig:scheduler} shows an expert state from server~0 being split across different NICs: the server-local fabric allows its chunks to reach different NICs, while existing token traffic has already consumed part of the communication budget on each path. A chunk is assigned to a path only when the remaining send budget at the source and receive budget at the destination can accommodate it. The \emph{Expert Scheduler} therefore spreads the chunks across available paths instead of concentrating the entire expert transfer on an already loaded path.

The Scheduler admits a replica only if it can place all chunks within the remaining budgets. Otherwise, it defers both the replica and the associated route redirection.

\para{Preserving overlap.}
Expert-state transfers share the same communication path as redirected token traffic, allowing Obscura to coordinate their progress without introducing a separate transfer path. A destination server starts expert computation once its redirected tokens and selected expert states are available, without waiting for unrelated transfers on other servers. This preserves the planned computation--communication overlap without introducing a cluster-wide synchronization point. Further scheduling and CUDA implementation details are provided in \hyperref[app:runtime]{Appx.~\ref*{app:runtime}}.

\if 0
\suppressfloats[t]
\begin{algorithm}[t]
  \small
  \caption{\textsc{One MoE Layer under Obscura}}
  \label{alg:layer_control}
  \begingroup
    \begin{algorithmic}[1]
      \Require
        \Statex $\mathrm{tokens}$: each rank's input activations of the current microbatch;
        \Statex $\pi$: default placement (one home instance per expert);
        \Statex $C_r, T_r, B_r$: every rank $r$'s measurements of the previous layer; \quad $\rho$: margin.
      \Ensure
        \Statex $\pi'$, $\{x_{e'}\}$: committed placement and routes; $\mathcal{P}$: transfer plan;
        \Statex $C_r', T_r'$: this layer's measurements, for the next layer.
      \State $\{x_e\} \leftarrow \Call{Router}{\mathrm{tokens}}$
        \Cmt{For the model's top-$k$ routing, perform \name}
      \State $B_r' \leftarrow \Call{ProbeBudgets}{C_r, T_r, B_r, \rho}$
      \State $(\pi', \{x_{e'}\}, \widetilde{B}) \leftarrow \Call{PlanReplica}{\pi, \{x_e\}, B_r'}$
      \State $\mathcal{P} \leftarrow \Call{ScheduleChunks}{\pi', \{x_{e'}\}, \widetilde{B}}$
      \State $(\mathrm{out},\, C_r', T_r') \leftarrow \Call{MoEForward}{\{x_{e'}\}, \mathcal{P}}$
        \Cmt{Dispatch, Expert GEMM, Combine}
    \end{algorithmic}
  \endgroup
\end{algorithm}

\fi
\section{Implementation}
\label{sec:implementation}

We implement \name as a PyTorch/CUDA extension of DeepEP's high-throughput path~\cite{deepep}, adding approximately 7.6K lines of code. It retains the hierarchical CUDA IPC and GPU-initiated IBGDA data plane for high-throughput prefill and training. As shown in Fig.~\ref{fig:impl}, \name adds device-resident feedback, cross-server rebalancing, and expert-state movement to the MoE forward path. Feedback, planning, and routing remain on the GPU, while the host submits asynchronous operators with handles and dependency events.

\subsection{GPU-Resident Control Loop}
\label{sec:impl_control}

\begin{figure}[t]
    \centering
    \includegraphics[width=\linewidth]{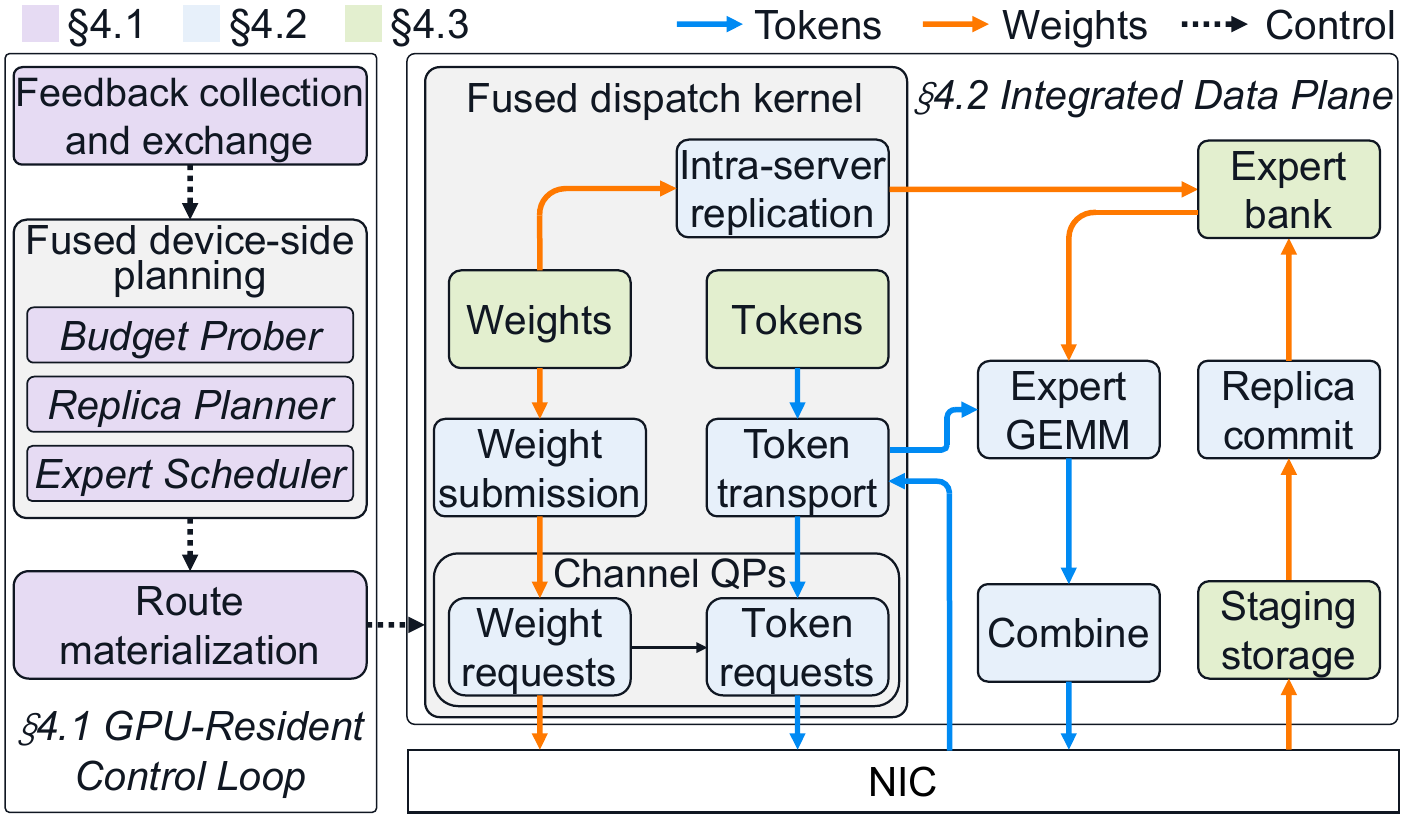}
    \caption{Implementation with GPU-resident control loop and integrated data plane.}
    \label{fig:impl}
\end{figure}

\para{Feedback collection and exchange.}
The left side of Fig.~\ref{fig:impl} implements the GPU-resident control loop. Separate Attention and Expert feedback chains collect recent compute and communication measurements. A record becomes available after both its compute and communication measurements complete. The communication interval spans histogram construction through replica commit and excludes Combine. Expert feedback uses adjacent-layer measurements, while the current routing histogram captures fresh routing demand. The histogram exchange publishes the latest completed observations and current route counts over IBGDA. Same-lane synchronization establishes cross-server visibility, and CUDA IPC distributes the snapshot within each server.

\para{Fused device-side planning.}
A single-block CUDA kernel implements the Budget Prober, Replica Planner, and Expert Scheduler using a shared snapshot and tentative allocation state. The Prober derives send and receive communication budgets from observed weight volume, computation--communication overlap, and recent weight throughput. The Planner uses the current routing histogram to construct cross-server replica placements and route quotas that reduce server-level imbalance. The Scheduler uses trial byte counters to assign each complete expert state across feasible communication paths in 256~KB chunks. It commits the route quotas and path assignments only when the complete expert state fits within the available budgets. The same block incorporates cross-server replicas into intra-server placement, then verifies the resulting placement, replica capacity, and expected load reduction. Missing or incoherent feedback disables cross-server rebalancing, while failed placement checks retain intra-server rebalancing only.

\para{Route materialization.}
The planning kernel emits expert slots, valid route counts, and grouped-GEMM offsets. A subsequent kernel maps each original top-k route to its execution rank, expert slot, grouped row, and token destination. Dispatch consumes this route map, while Expert GEMM uses the planned grouped offsets.

\subsection{Integrated Data Plane}
\label{sec:impl_dataplane}

The right side of Fig.~\ref{fig:impl} implements the integrated data plane. Weight and token traffic use separate storage but share one high-priority communication stream, channel progress engine, and per-channel reliable-connection (RC) queue pairs (QPs).

\para{Weight-first dispatch.}
The Dispatch kernel carries out both intra-server and cross-server weight movement. After a server-local barrier prepares the expert bank, intra-server replication copies weights directly into the selected bank through CUDA IPC/NVLink using existing sender cooperative thread arrays (CTAs). For cross-server movement, forwarder CTAs gather selected shards from their owner GPUs into staging while coordinators issue IBGDA writes. Both weight paths execute within the Dispatch kernel.

On each channel, the coordinator posts all assigned weight requests and a completion marker before the token sender posts token requests. After intra-server replication and QP handoff, tokens can progress while remote weights remain in flight. Channels pipeline independently, so weight gathering on one channel can overlap token progress on another.

\para{Replica commit and expert execution.}
Cross-server weights first land in staging storage. After the Dispatch kernel completes, replica commit copies them into destination replica slots in the selected expert bank, acknowledges staging consumption, and publishes bank readiness through a server-local barrier. The Dispatch completion event covers both token placement and compute-visible weights. Expert GEMM waits for this event. Readiness is tracked at bank granularity, and synchronization remains server-local.

\para{Operator consistency.}
To preserve logical MoE semantics after route redirection, Dispatch, Expert GEMM, and Combine share a handle binding the route map, grouped offsets, inverse map, and expert bank. Hierarchical token transport sends each source token once per destination server. The grouped receive path expands it into the planned expert rows. Each valid route executes once using a complete copy of its logical expert. Pre-Combine applies each FP32 routing weight once through the inverse map and reduces local contributions into BF16 rows for reverse transport. Padding has no inverse entry and contributes nothing. Results preserve source-token order and logical MoE semantics subject to accumulation order and BF16 rounding.

\subsection{Runtime State and Concurrency}
\label{sec:impl_state}

\para{Preallocated runtime state.}
The green elements in Fig.~\ref{fig:impl} show the runtime state and storage used by the data plane. The runtime preallocates three plan slots for metadata and execution buffers, three weight transport slots for NIC-visible bytes, and two expert banks for GEMM. It also reserves planner scratch, route maps, transport queues, and registered expert pools during initialization. Model activations and GEMM intermediates remain managed by PyTorch.

\para{Two-microbatch concurrency.}
Two microbatches overlap on compute and communication streams connected by CUDA events. The runtime submits the second Attention before the first Dispatch, then the second Dispatch before the first Expert GEMM. This ordering allows Dispatch to overlap with Attention and Expert computation from the other microbatch while communication CTAs remain resident. Each GEMM waits for its own Dispatch, and each next-layer Attention waits for its preceding Combine. Alternating expert banks allow weight preparation to overlap computation while protecting weights still in use.

\para{Lifetime management.}
Plan slot generations and CUDA events protect metadata until Dispatch, Expert GEMM, and Combine finish. Weight transport slots require acknowledgments of staging consumption and retirement of outstanding NIC requests before reuse. These independent lifetime rules isolate overlapping invocations while allowing neighboring microbatches to progress asynchronously.

\section{Experimental Evaluation}\label{sec:testbed}

In this section, we cover testbed setup (Section~\ref{sec:testbed_setup}), followed by prefill performance (Section~\ref{sec:testbed_e2e}), sensitivity analysis (Section~\ref{sec:testbed_sensitivity}), runtime overhead (Section~\ref{sec:testbed_overhead}), and training performance (Section~\ref{sec:testbed_training}).

\subsection{Setup}\label{sec:testbed_setup}

\para{Testbed.}
We evaluate Obscura on 64 NVIDIA H20 GPUs across eight servers. Each server contains eight GPUs interconnected by NVLink, with 96~GB of memory per GPU and 900~GB/s aggregate bidirectional bandwidth per GPU, and four 400~Gbps NICs, each exposed as two 200~Gbps GPU-facing logical interfaces. We evaluate EP16, EP32, and EP64 across two, four, and eight servers. Intra-server expert movement uses CUDA IPC over NVLink, while cross-server expert movement uses NVSHMEM 3.4.5 with IBGDA. The software stack uses CUDA 12.8, and PyTorch 2.11.

% \para{Models.}
% We evaluate \name with two production-scale MoE models, \ds~\cite{deepseek671b} and \qwen~\cite{qwen3}. \dsshort contains a three-layer dense prefix followed by 58 MoE layers, with 256 routed experts and hidden size 7168. \qwenshort contains 94 MoE layers, with 128 routed experts and hidden size 4096. Both models activate eight experts per token.
\para{Models.}
We evaluate \name with two production-scale MoE models, \ds~\cite{deepseek671b} and \qwen~\cite{qwen3}. \dsshort contains a three-layer dense prefix followed by 58 MoE layers, with 256 routed experts and hidden size 7168. \qwenshort contains 94 MoE layers, with 128 routed experts and hidden size 4096. Both models activate 8 experts per token.
% 1. \dsshort contains [3-layer] dense prefix followed by 58 MoE layers
% 2. Both models activate [8] experts per token.
% [xxx] is modified

\para{Workloads.} 

For each model, we run full-depth prefill inference on our GPU testbed. Across a range of inference benchmarks, we consistently observe substantial skew in expert demand. Fig.~\ref{fig:motivation_observations} visualizes the per-layer routing skew captured during DeepSeekV3 prefill. Each rank processes 4096 tokens per microbatch under weak scaling. Resident weights retain production shapes with deterministic synthetic values.

\para{Baselines.}
We compare \name against NCCL~\cite{nccl}, DeepEP~\cite{deepep}, MoonEP~\cite{moonep}, and UltraEP~\cite{ultraep}. NCCL and DeepEP retain the original expert placement, whereas MoonEP and UltraEP perform intra-server expert rebalancing; UltraEP uses DeepEP for token communication. All methods use identical routing traces, model shapes, and datatypes.

\para{Metrics.}
We report algorithm bandwidth (AlgoBW), rank max/mean, and time to first token (TTFT). AlgoBW measures aggregate logical goodput from Gate completion to Combine completion, covering both computation and communication along the MoE path. Rank max/mean is the maximum unpadded execution-route token count across ranks normalized by their mean; 1 indicates perfect balance. Both metrics are averaged over MoE layers. TTFT is the maximum complete-prefill latency across ranks, excluding service queueing.

\para{Parameters.}
Unless otherwise specified, we use the overlap factor $\rho=0.9$, reserving 10\% of the predicted computation duration for runtime variation.

\subsection{Prefill Performance}\label{sec:testbed_e2e}

\begin{figure}[t]
    \centering
    \includegraphics[width=\linewidth]{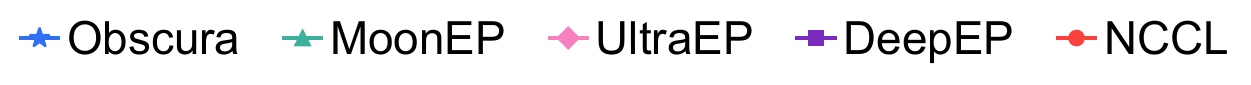}
    \subfloat[]{\includegraphics[width=0.48\linewidth]{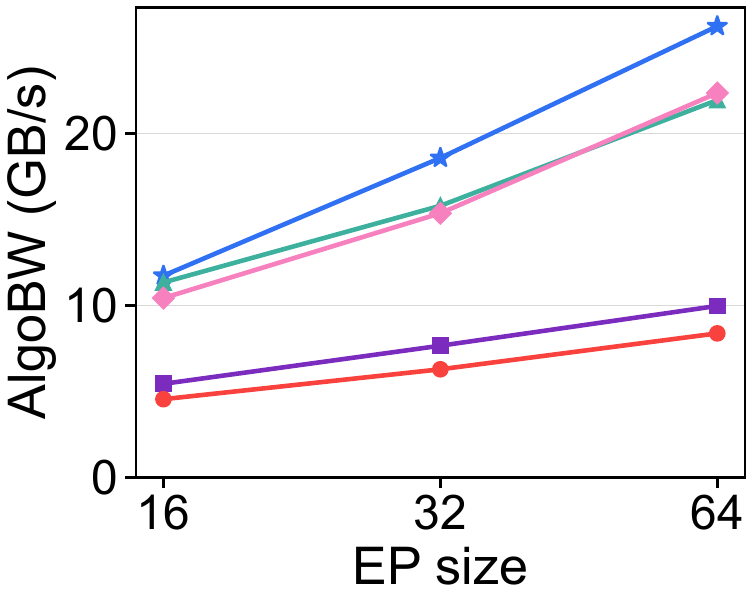}\label{fig:testbed_algobw_ds}}\hfill
    \subfloat[]{\includegraphics[width=0.48\linewidth]{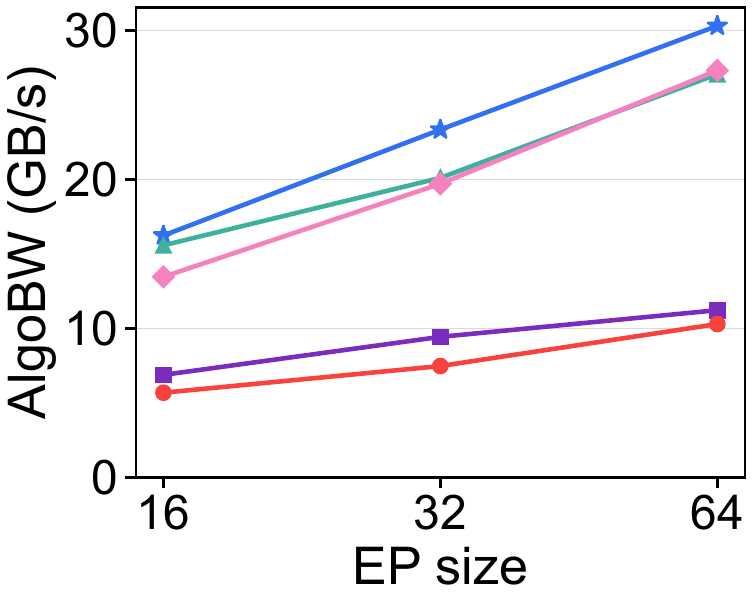}\label{fig:testbed_algobw_qwen}}
    \caption{[Testbed] AlgoBW across EP scales for (a) \dsshort and (b) \qwenshort.}
    \label{fig:testbed_algobw}
\end{figure}

\para{Higher AlgoBW.}
Fig.~\ref{fig:testbed_algobw} compares AlgoBW across EP scales for both workloads. \name achieves the highest AlgoBW in all six configurations, exceeding MoonEP by 3.5--19.6\%, with gains of 19.6\% for \dsshort and 12.0\% for \qwenshort at EP64. DeepEP improves token communication but retains the original expert placement, allowing routing skew to create hot ranks and a long expert compute tail. MoonEP and UltraEP further reduce this skew through runtime expert rebalancing, yet residual server-level imbalance can still leave the most heavily loaded server on the critical path. \name uses the available communication budget to move expert work across servers and then rebalances execution within each server. Redistributing work shortens the compute tail on the busiest server, while overlap hides the added expert-state and token transfers. Combine therefore finishes earlier, increasing AlgoBW.

\begin{figure}[!t]
    \centering
    \includegraphics[width=\linewidth]{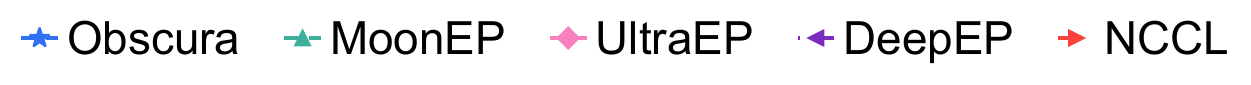}
    \subfloat[]{\includegraphics[width=0.48\linewidth]{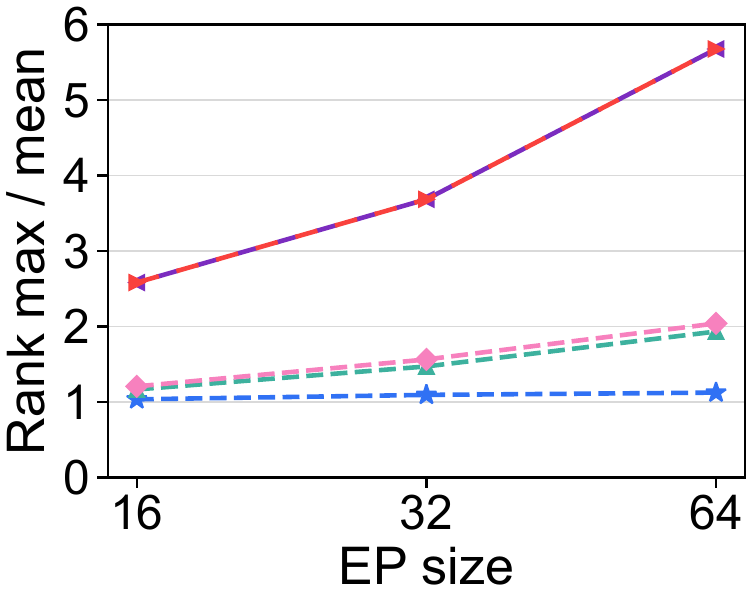}\label{fig:testbed_balance_ds}}\hfill
    \subfloat[]{\includegraphics[width=0.48\linewidth]{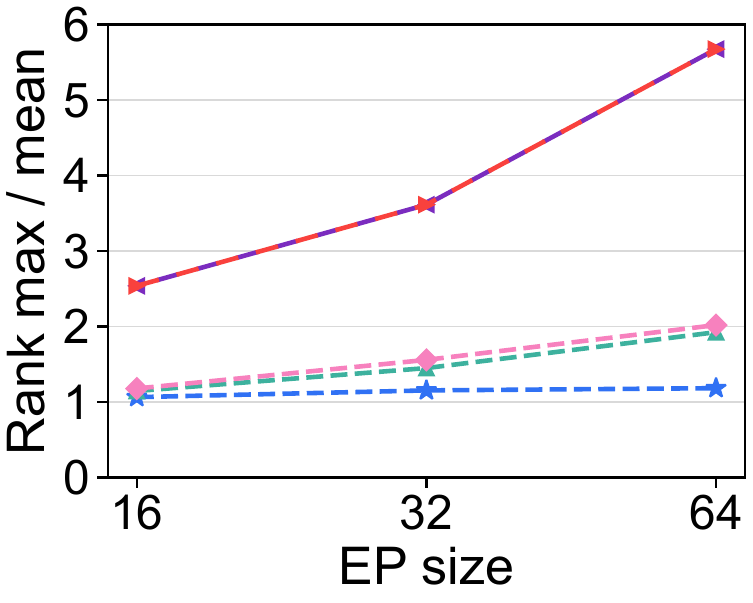}\label{fig:testbed_balance_qwen}}
    \caption{[Testbed] Rank max/mean across EP scales for (a) \dsshort and (b) \qwenshort.}
    \label{fig:testbed_balance}
\end{figure}

\para{Scalable load balance.}
Fig.~\ref{fig:testbed_balance} shows that \name maintains a rank max/mean of 1.04--1.18 from EP16 to EP64. DeepEP and NCCL retain the original placement, reaching about 5.68 at EP64. MoonEP and UltraEP remove much of this skew, but their residual imbalance grows with scale. At EP64, MoonEP reaches 1.93 for both workloads, while UltraEP reaches 2.04 for \dsshort and 2.02 for \qwenshort. Under our testbed configuration, both rebalance within each server without changing its aggregate demand, leaving increasing server-level imbalance as EP scales. \name instead redirects work across servers within the communication budget, then balances within each server. This two-stage rebalancing removes 78.6--86.7\% of MoonEP's excess imbalance above one for \dsshort and 55.8--80.2\% for \qwenshort, keeping the maximum rank load close to the mean.

\begin{figure}[!t]
    \centering
    \includegraphics[width=0.60\linewidth]{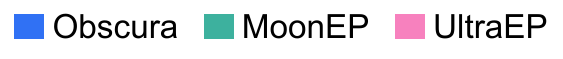}
    \subfloat[]{\includegraphics[width=0.48\linewidth]{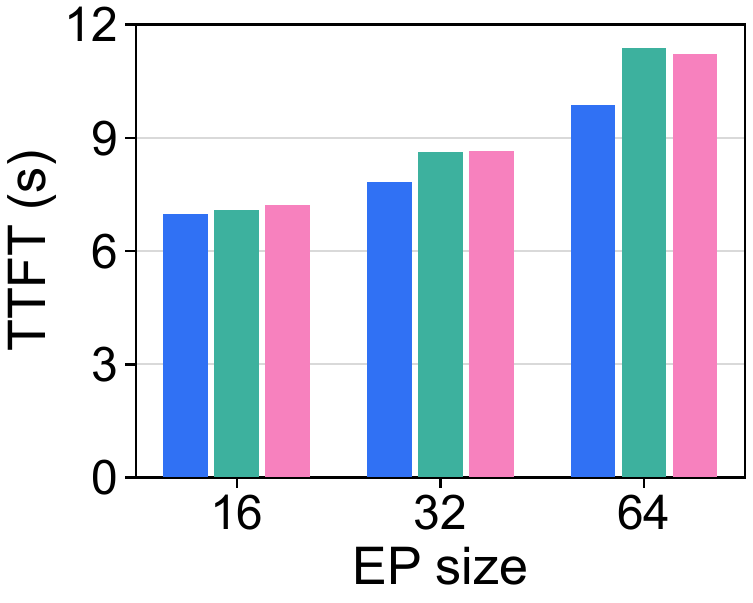}\label{fig:testbed_ttft_ds}}\hfill
    \subfloat[]{\includegraphics[width=0.48\linewidth]{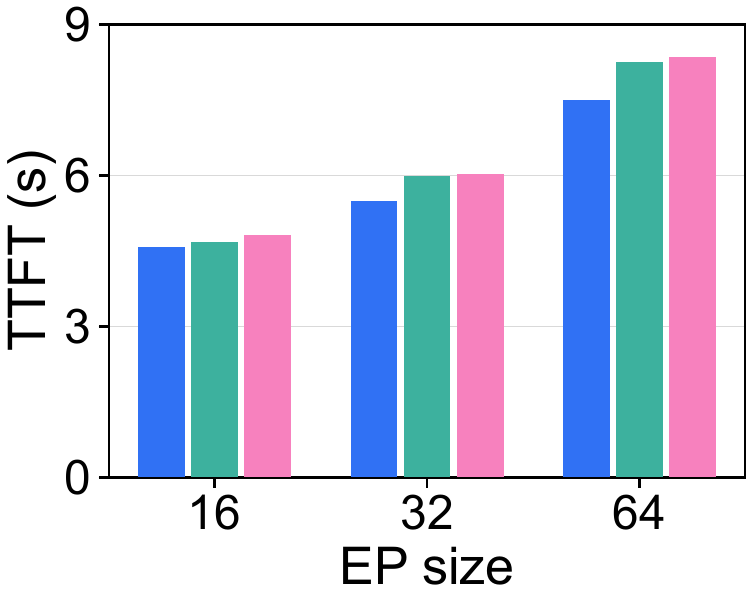}\label{fig:testbed_ttft_qwen}}
    \caption{[Testbed] Complete-prefill TTFT across EP scales for (a) \dsshort and (b) \qwenshort.}
    \label{fig:testbed_ttft}
\end{figure}

\para{Lower prefill latency.}
Fig.~\ref{fig:testbed_ttft} reports complete-prefill TTFT. \name remains the fastest at every configuration, reducing TTFT over MoonEP by up to 13.2\%. At EP32, \name takes \us{7.82} for \dsshort and \us{5.50} for \qwenshort, reducing TTFT by 9.3\% and 8.2\%, respectively. At EP64, the reductions reach 13.2\% and 9.2\%. For each microbatch, Attention in the next layer depends on the current layer's Combine. By shortening the compute tail before Combine, \name lets the next layer start earlier. These per-layer savings accumulate across the model and remain visible after including Attention, expert preparation, and the final output head.

\subsection{Sensitivity Analysis}\label{sec:testbed_sensitivity}

\begin{figure}[!t]
    \centering
    \subfloat[]{\includegraphics[width=0.48\linewidth]{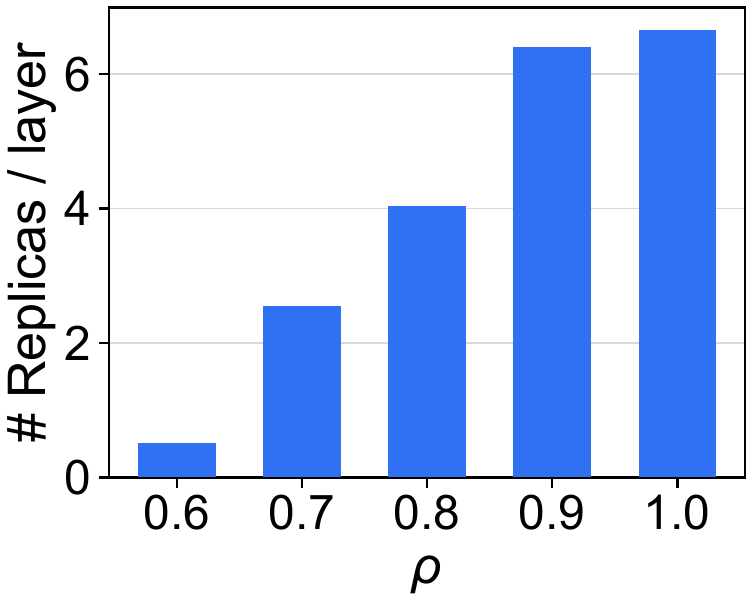}\label{fig:testbed_rho_moves}}\hfill
    \subfloat[]{\includegraphics[width=0.48\linewidth]{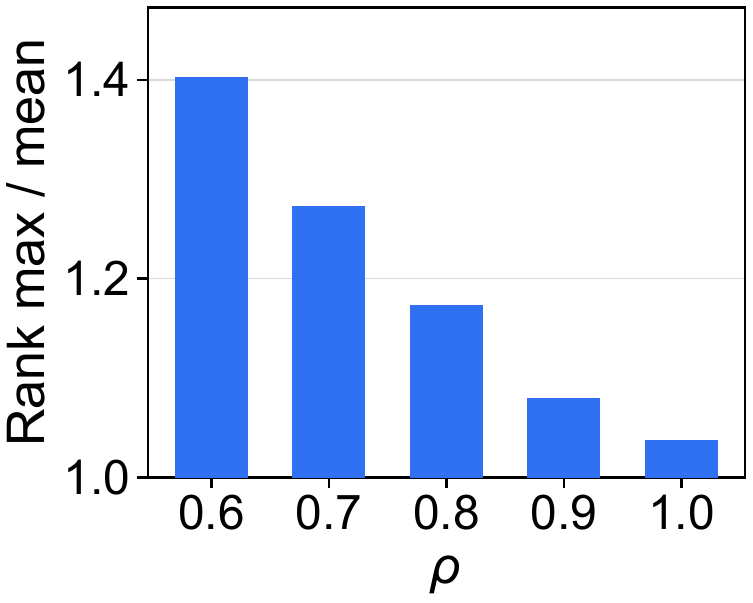}\label{fig:testbed_rho_balance}}
    \caption{[Testbed] Impact of the overlap factor $\rho$ for \dsshort at EP32. (a) Admitted cross-server replicas per layer. (b) Rank max/mean.}
    \label{fig:testbed_rho}
\end{figure}

\para{Impact of $\rho$.}
Fig.~\ref{fig:testbed_rho} varies $\rho$ from 0.6 to 1.0 with at most 16 cross-server replicas per layer. Across this range, the number of admitted cross-server replicas increases $12.9\times$, while rank max/mean decreases by 26.0\%. At $\rho=0.9$, \name admits 6.40 replicas per layer and reaches a rank max/mean of 1.08, capturing most of the gain at $\rho=1.0$. Mean uncovered expert-state time remains zero across the sweep. We therefore use $\rho=0.9$ by default, reserving 10\% of the predicted computation duration for runtime variation.

\begin{figure}[t]
    \centering
    \subfloat[]{\includegraphics[width=0.48\linewidth]{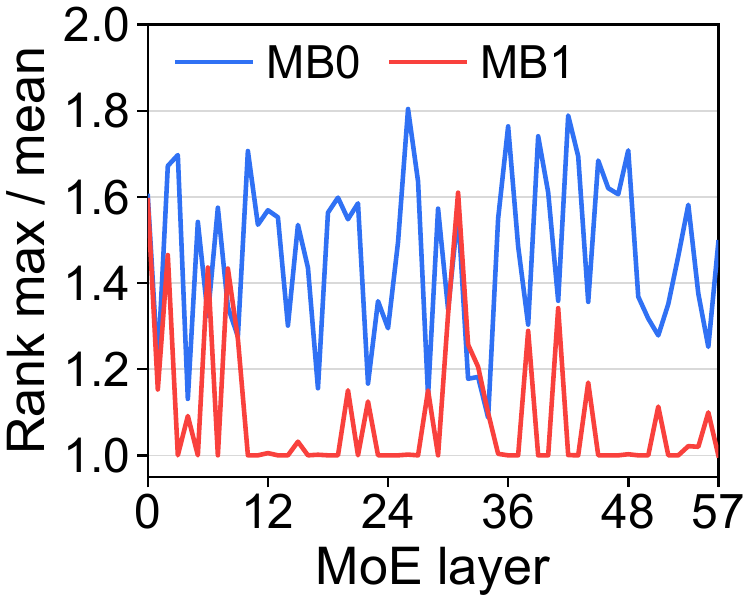}\label{fig:testbed_layer_balance}}\hfill
    \subfloat[]{\includegraphics[width=0.48\linewidth]{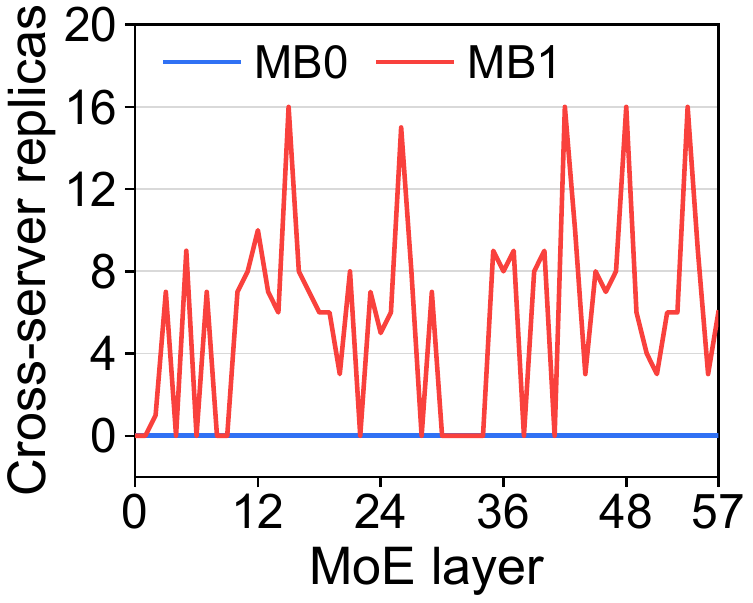}\label{fig:testbed_layer_moves}}
    \caption{[Testbed] Adaptation to execution variation for \dsshort at EP32. (a) Rank max/mean. (b) Admitted cross-server replicas per layer.}
    \label{fig:testbed_layers}
\end{figure}

\para{Adaptation to execution variation.}
Fig.~\ref{fig:testbed_layers} compares two microbatches, MB0 and MB1, across 58 MoE layers. Their observed computation and communication durations lead to different communication budgets. For MB0, the available budgets admit no cross-server replicas, and mean rank max/mean is 1.47. For MB1, \name admits 334 cross-server replicas across 43 layers, peaking at 16 in one layer, and reduces mean rank max/mean to 1.09, compared with 1.47 for MoonEP on the same routing input. These results show that \name adapts cross-server rebalancing to execution variation, admitting replicas when sufficient communication can be hidden and retaining intra-server rebalancing otherwise.

\para{Impact of token scale.}
Fig.~\ref{fig:testbed_batch} varies tokens per rank from 512 to 16K for \dsshort at EP32 while preserving the routing proportions. MoonEP remains near a rank max/mean of 1.47, while DeepEP remains at 3.69. At 512 tokens, \name admits no cross-server replicas and matches MoonEP. As the token count increases, \name reduces rank max/mean to 1.14 at 2K and 1.06 at 4K, removing 88.3\% of MoonEP's excess imbalance at 4K. As the number of tokens per expert grows, the computation window expands while the size of each expert transfer stays fixed. The improvement saturates beyond 4K, with rank max/mean of 1.08 at 8K and 1.09 at 16K, as increased token traffic also consumes the available communication budget.

\para{Prefill and decoding.}
In disaggregated serving, prefill and decoding run on separate instances and can be optimized independently. Prefill typically processes enough tokens per expert to make expert GEMMs compute-bound. Decoding often processes far fewer tokens per expert, making GPU memory bandwidth the bottleneck and leaving less computation over which to amortize expert transfers.

\subsection{Runtime Overhead}\label{sec:testbed_overhead}

\begin{figure}[t]
    \centering
    \begin{minipage}[t]{0.475\linewidth}
        \centering
        \includegraphics[width=\linewidth]{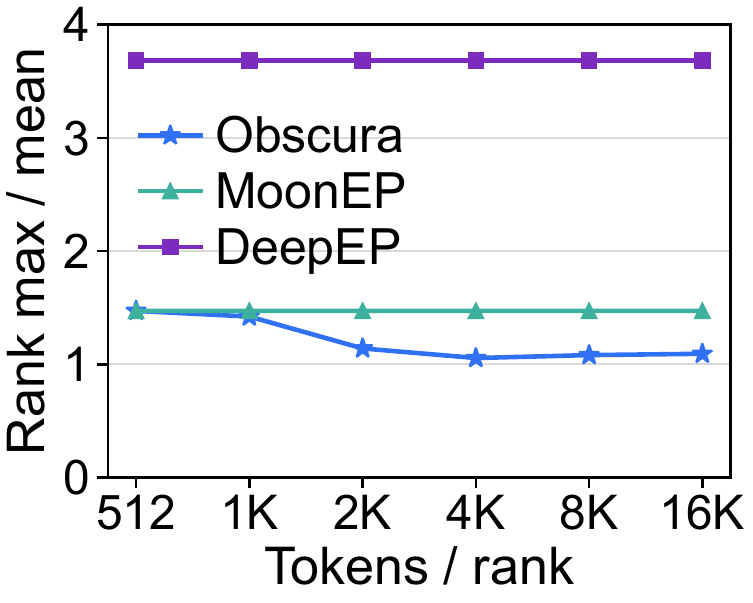}
        \caption{[Testbed] Rank max/mean across token scales.}
        \label{fig:testbed_batch}
    \end{minipage}\hfill
    \begin{minipage}[t]{0.475\linewidth}
        \centering
        \includegraphics[width=\linewidth]{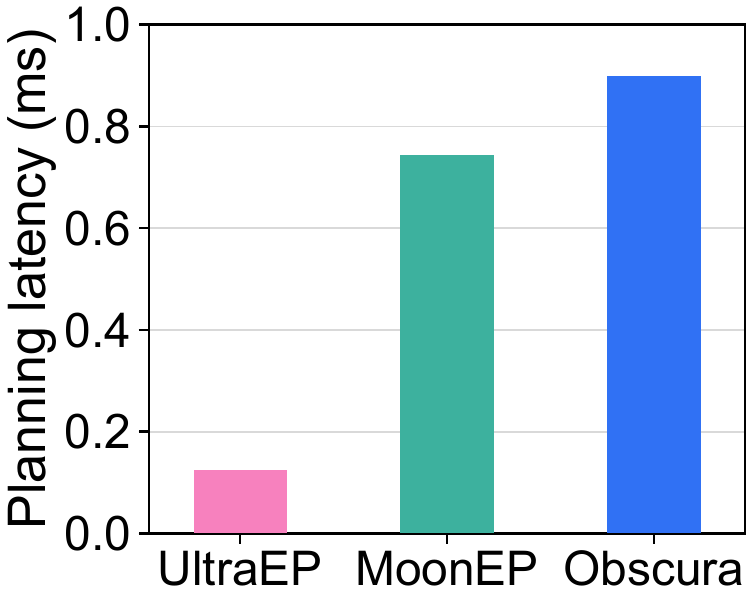}
        \caption{[Testbed] Planner overhead for \dsshort.}
        \label{fig:testbed_planner}
    \end{minipage}
\end{figure}

\para{Planning latency.}
Fig.~\ref{fig:testbed_planner} reports device-side planning latency for \dsshort at EP32. We sum the two planner invocations in each layer and average across all 58 MoE layers. UltraEP, MoonEP, and \name take \ums{0.12}, \ums{0.74}, and \ums{0.90}, respectively. Compared with MoonEP, \name spends less than \ums{0.2} more per layer to plan placement across servers. Total planning time remains below 1~ms per layer.

\subsection{Training Performance}\label{sec:testbed_training}

\para{Training setup.}
We deploy \name in Megatron-LM 0.16.0rc0~\cite{tp} and evaluate full-parameter continued pretraining of Qwen3-30B-A3B~\cite{qwen3} on four of the eight H20 servers from Section~\ref{sec:testbed_setup}, using EP32. We use a smaller model than in prefill because full-parameter training requires substantially more GPU memory. The model consists of 48 Transformer layers and 128 routed experts with Top-8 routing, and is trained on the RedPajama-Data-1T sample~\cite{redpajama,redpajama_github}. Each rank processes two 4096-token sequences per logical microbatch, with two logical microbatches per optimizer update. We execute the complete training step, including forward, activation recomputation, backward, distributed gradient and parameter communication, and the AdamW update, and compare against MoonEP under identical settings. We exclude the first update for initialization and report the mean of the next two using the maximum completion time across ranks.

Auxiliary balancing losses influence expert selection, and token dropping limits the load on individual experts. After routing, \name balances the remaining work across ranks while preserving the Gate's expert assignments.

\begin{figure}[t]
    \centering
    \includegraphics[width=0.4\linewidth]{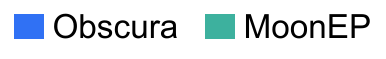}\par
    \subfloat[]{\includegraphics[width=0.48\linewidth]{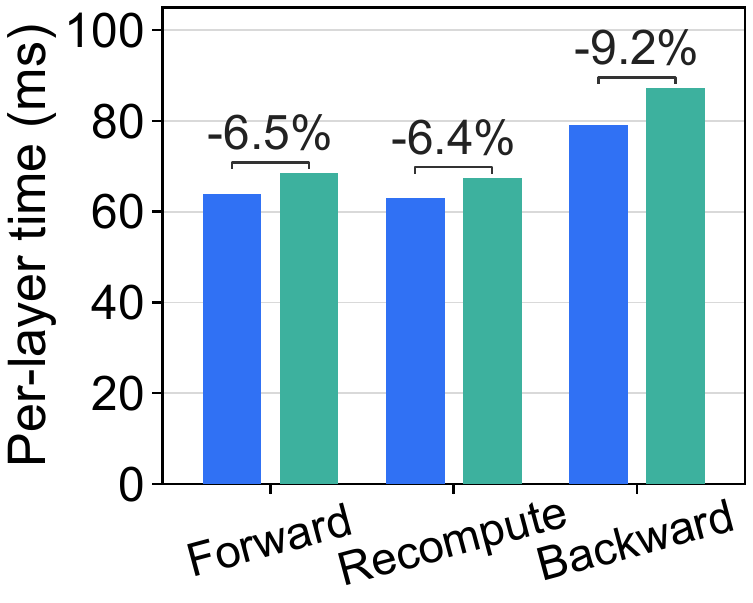}\label{fig:testbed_training_phase}}\hfill
    \subfloat[]{\includegraphics[width=0.48\linewidth]{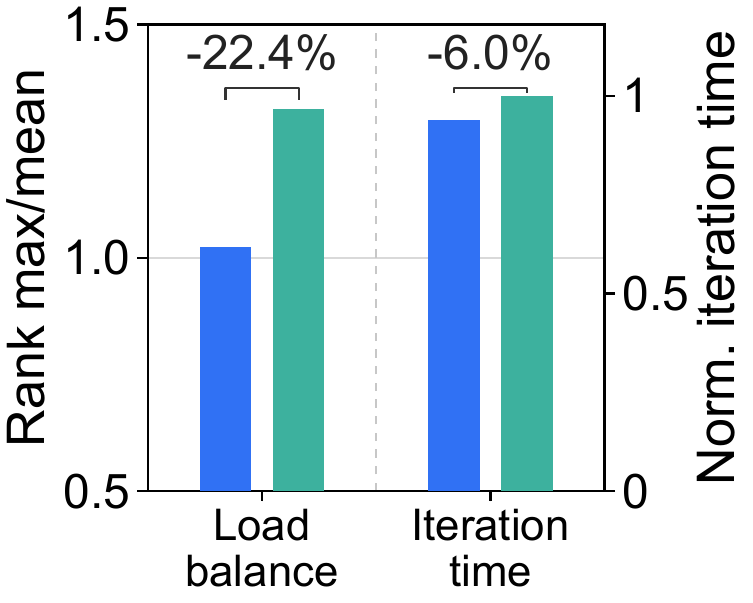}\label{fig:testbed_training_iteration}}
    \caption{[Testbed] Training performance for Qwen3-30B-A3B at EP32. (a) Per-layer training phase latency. (b) Rank max/mean and normalized iteration time.}
    \label{fig:testbed_training}
\end{figure}

\para{Training phase latency.}
Fig.~\ref{fig:testbed_training_phase} reports the max-rank per-layer latency for forward, activation recomputation, and backward. Compared with MoonEP, \name reduces forward latency from \ums{68.4} to \ums{64.0}, recomputation latency from \ums{67.4} to \ums{63.0}, and backward latency from \ums{87.2} to \ums{79.2}, corresponding to reductions of 6.5\%, 6.4\%, and 9.2\%, respectively. Full-layer activation recomputation reexecutes the Transformer layer, including its MoE forward path, so the improved expert load balance benefits both the original forward pass and recomputation. During backward, \name reuses the expert placement retained from recomputation. Although cross-server experts introduce additional gradient-return traffic, the reduction in the expert compute tail during backward outweighs this communication cost, resulting in a 9.2\% reduction in backward latency.

\para{Training iteration time.}
Fig.~\ref{fig:testbed_training_iteration} reports the complete optimizer-step time and rank-level load balance. Compared with MoonEP, \name reduces the max-rank iteration time from \us{12.48} to \us{11.73}, a 6.0\% reduction, while decreasing rank max/mean from 1.32 to 1.02 for the logical microbatch using cross-server placement. The improved load balance shortens the expert compute tail across forward, recomputation, and backward. Across the complete optimizer step, \name saves \us{0.75} even after accounting for the cost of returning gradients from cross-server replicas.

\section{Simulation Evaluation}\label{sec:eval}

In this section, we cover simulation setup (Section~\ref{sec:eval_setup}), followed by hardware sensitivity (Section~\ref{sec:hardware_sensitivity}), workload sensitivity (Section~\ref{sec:skew}), EP scaling (Section~\ref{sec:sensitivity}), network dynamics (Section~\ref{sec:contention}), and simulation validation (Section~\ref{sec:validation}).

\subsection{Simulation Setup}\label{sec:eval_setup}

\begin{figure}[t]
    \centering
    \includegraphics[width=\linewidth]{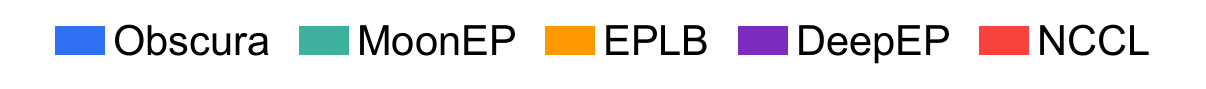}

    \subfloat[]{\includegraphics[width=0.48\linewidth]{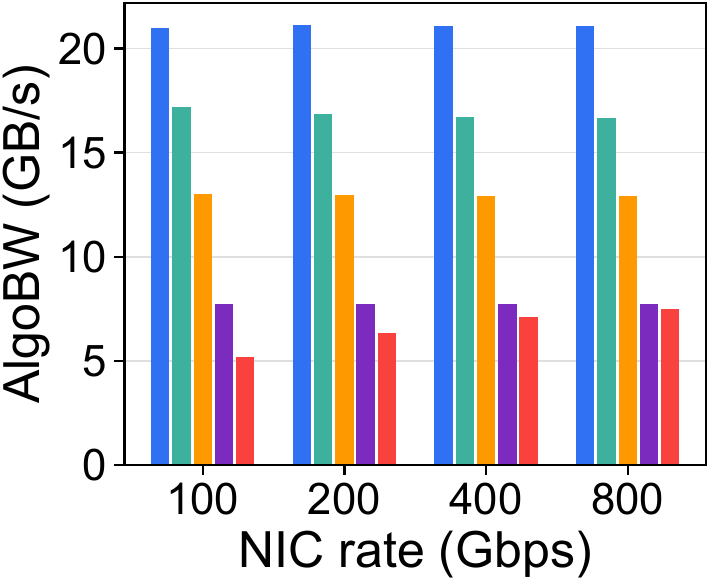}\label{fig:e2e_dsv3}}\hfill
    \subfloat[]{\includegraphics[width=0.48\linewidth]{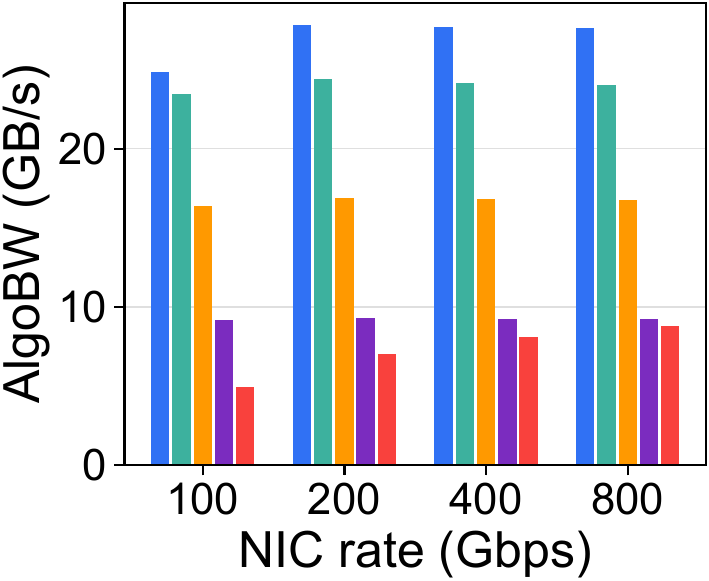}\label{fig:e2e_qwen}}
    \caption{[Simulation] AlgoBW with varying NIC bandwidth for (a) \dsshort and (b) \qwenshort at EP32.}
    \label{fig:e2e}
\end{figure}

\para{Simulation framework.}
We extend UEC htsim~\cite{htsim} to model the two-stream MoE execution. The simulator preserves the computation--communication overlap and execution dependencies. Detailed htsim configuration and stream modeling are provided in \hyperref[sec:apdx_htsim]{Appx.~\ref*{sec:apdx_htsim}}.

\para{Workloads.}
We use the same \ds and \qwen models and production layer-wise top-8 routing traces as in Section~\ref{sec:testbed_setup}. For workload sensitivity, we additionally generate receive-side Zipf and hot-$k$ routes using the \dsshort configuration. The Zipf parameter $\alpha$ ranges from 0.3 to 0.9, with larger $\alpha$ indicating more concentrated routing. Hot-$k$ assigns 80\% of the routing probability uniformly to $k$ hot experts and the remaining 20\% to the others.

\para{Configurations.}
Unless otherwise specified, we use the same default configuration as the testbed in Section~\ref{sec:testbed_setup}. We vary NIC bandwidth from 100 to 800~Gbps, compute throughput from 100 to 1000~TFLOP/s, tokens per rank from 128 to 16K, and EP from 16 to 256. For network dynamics, we inject background traffic with constant bit rate to reduce the available cross-server bandwidth from 200 Gbps to 40 Gbps.

\para{Baselines.}
We use the same NCCL~\cite{nccl}, DeepEP~\cite{deepep}, and MoonEP~\cite{moonep} baselines as in Section~\ref{sec:testbed_setup}, and additionally include EPLB~\cite{eplb}, which uses historical routing demand to determine a fixed replica placement. We give \name and MoonEP the same cap on temporary replicas. EPLB uses a fixed replica count.

\subsection{Hardware Sensitivity}\label{sec:hardware_sensitivity}

\para{Varying NIC bandwidth.}
Fig.~\ref{fig:e2e} shows AlgoBW as NIC bandwidth varies from 100 to 800~Gbps. \name consistently outperforms MoonEP, with gains of 22.0--26.5\% for \dsshort and 5.8--15.0\% for \qwenshort. Higher bandwidth reduces communication cost but does not remove server-level compute imbalance: DeepEP retains the original expert placement, while MoonEP rebalances only within each server. By using hidden communication for cross-server rebalancing, \name reduces this residual compute tail and preserves its advantage as NIC bandwidth increases.

\begin{figure}[t]
    \centering
    \includegraphics[width=\linewidth]{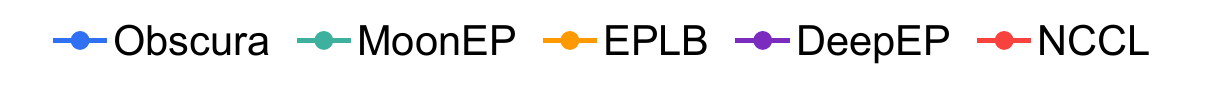}

    \subfloat[]{\includegraphics[width=0.48\linewidth]{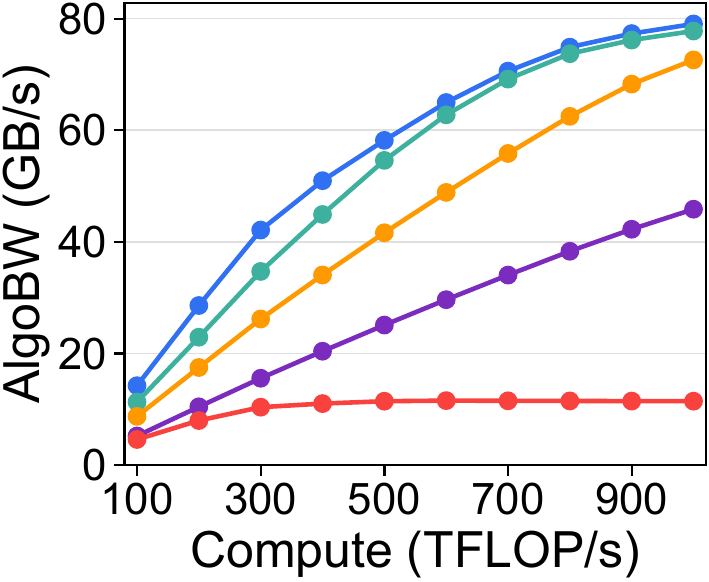}\label{fig:compute_dsv3}}%
    \subfloat[]{\includegraphics[width=0.48\linewidth]{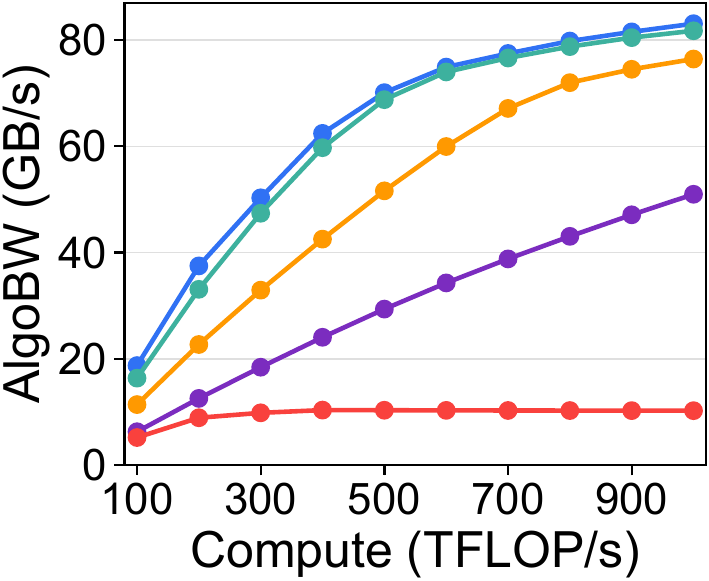}\label{fig:compute_qwen}}%
    \caption{[Simulation] AlgoBW with varying compute throughput for (a) \dsshort and (b) \qwenshort at EP32.}
    \label{fig:compute}
\end{figure}

\para{Varying compute throughput.}
Fig.~\ref{fig:compute} varies compute throughput from 100 to 1000~TFLOP/s. \name outperforms MoonEP by 25.9\% for \dsshort and 14.4\% for \qwenshort at 100~TFLOP/s, while the gap narrows to 1.6\% at 1000~TFLOP/s. With other resources fixed, faster computation shortens the compute tail, leaving less overlap for hiding expert-state transfers. These results complement the token-scale and NIC-bandwidth results: larger token scales provide more computation to amortize expert-state movement, while faster networks reduce transfer time.

\subsection{Workload Sensitivity}\label{sec:skew}

\begin{figure}[t]
    \centering
    \includegraphics[width=\linewidth]{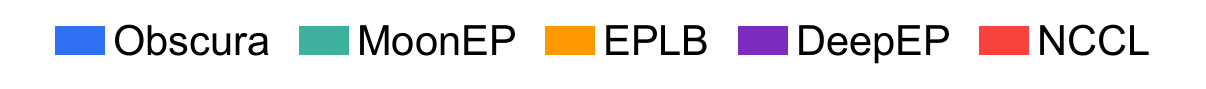}

    \subfloat[]{\includegraphics[width=0.48\linewidth]{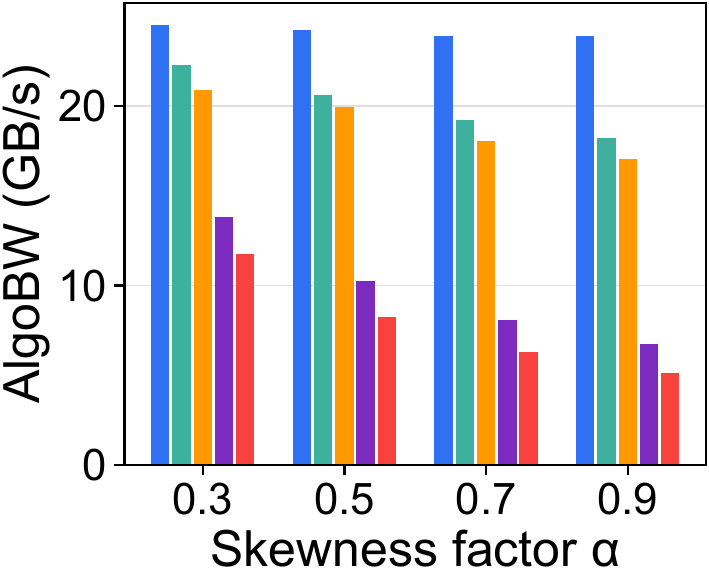}\label{fig:synthesized_skewness_factor}}%
    \subfloat[]{\includegraphics[width=0.48\linewidth]{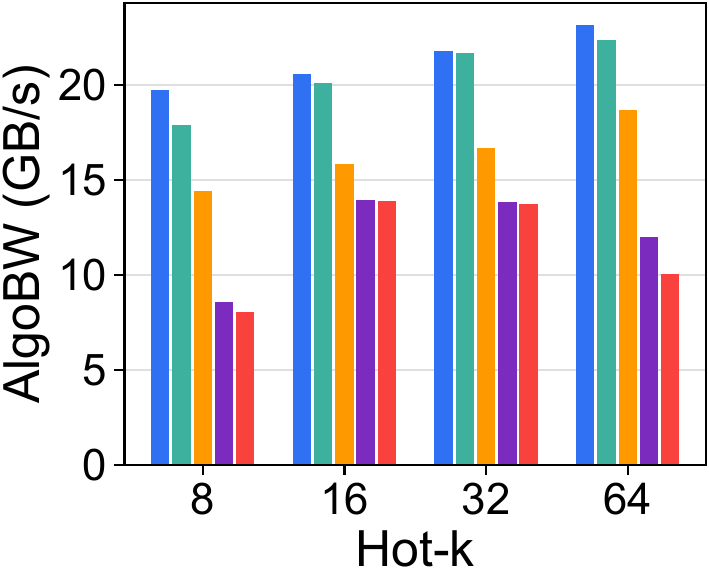}\label{fig:synthesized_hot_k}}%
    \caption{[Simulation] AlgoBW with varying (a) receive-side Zipf skew and (b) hot-$k$ hotspot concentration.}
    \label{fig:synthesized}
\end{figure}

\para{Varying routing skew.}
Fig.~\ref{fig:synthesized_skewness_factor} varies receive-side Zipf skew by increasing $\alpha$ from 0.3 to 0.9. \name degrades much less as skew increases, outperforming MoonEP by up to 30.9\%. Higher skew concentrates expert work on fewer servers; DeepEP retains the original placement, while MoonEP can rebalance only within each server. \name uses cross-server rebalancing to move work away from overloaded servers, reducing the resulting compute tail.

\para{Varying hotspot concentration.}
Fig.~\ref{fig:synthesized_hot_k} varies the number of hot experts from 8 to 64 while fixing their total routing probability at 80\%. \name consistently outperforms MoonEP, with the gain reaching 10.2\% at the extreme setting of $k=8$. Its advantage is larger as the incast increases.

\begin{figure}[t]
    \centering
    \includegraphics[width=\linewidth]{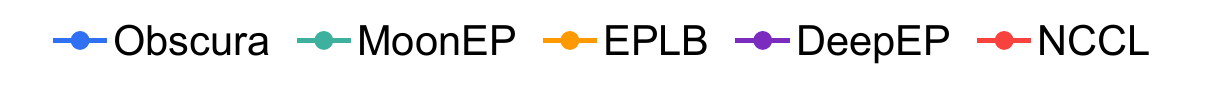}

    \subfloat[]{\includegraphics[width=0.48\linewidth]{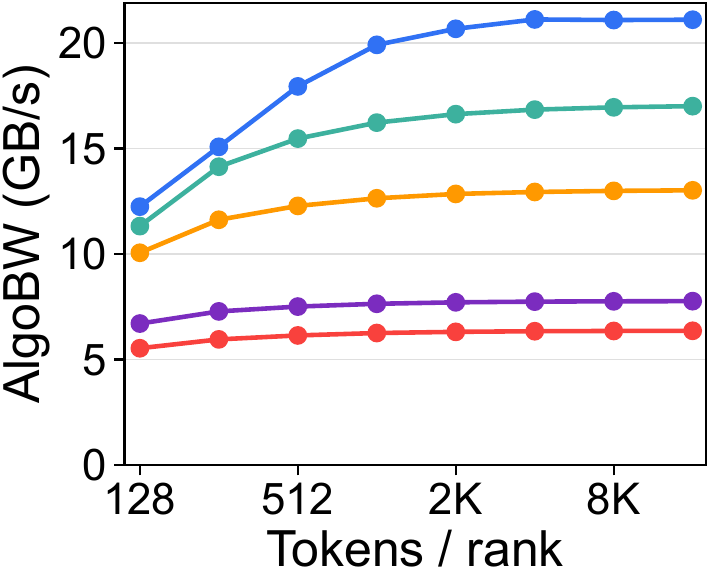}\label{fig:token_scale_dsv3}}%
    \subfloat[]{\includegraphics[width=0.48\linewidth]{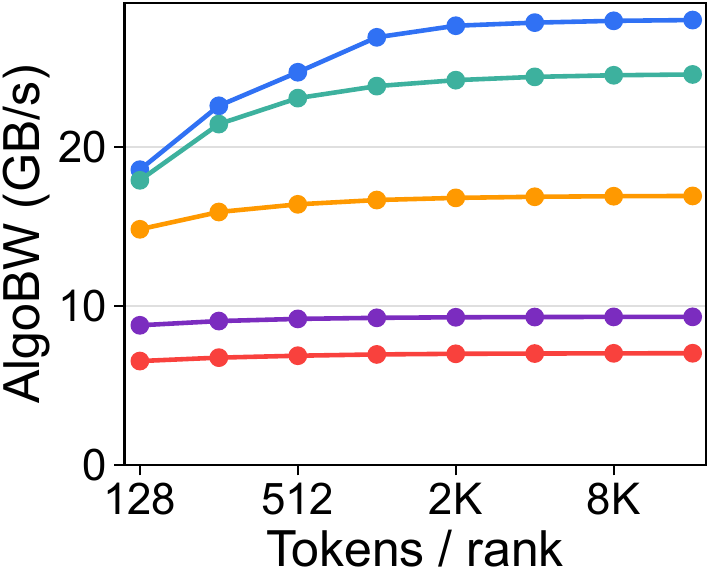}\label{fig:token_scale_qwen3}}%
    \caption{[Simulation] AlgoBW with varying token scale for (a) \dsshort and (b) \qwenshort at EP32.}
    \label{fig:token_scale}
\end{figure}

\para{Varying token scale.}
Fig.~\ref{fig:token_scale} varies tokens per rank from 128 to 16K. \name consistently outperforms MoonEP, with gains reaching 25.4\% for \dsshort and 14.1\% for \qwenshort. The advantage grows with token scale because a larger microbatch provides more expert computation to hide the fixed expert-state transfer cost, and then levels off once this cost is sufficiently amortized.

\subsection{EP Scaling}\label{sec:sensitivity}

\begin{figure}[t]
    \centering
    \includegraphics[width=\linewidth]{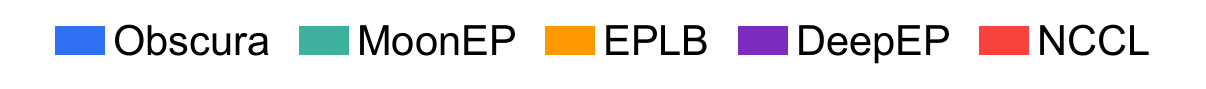}

    \subfloat[]{\includegraphics[width=0.48\linewidth]{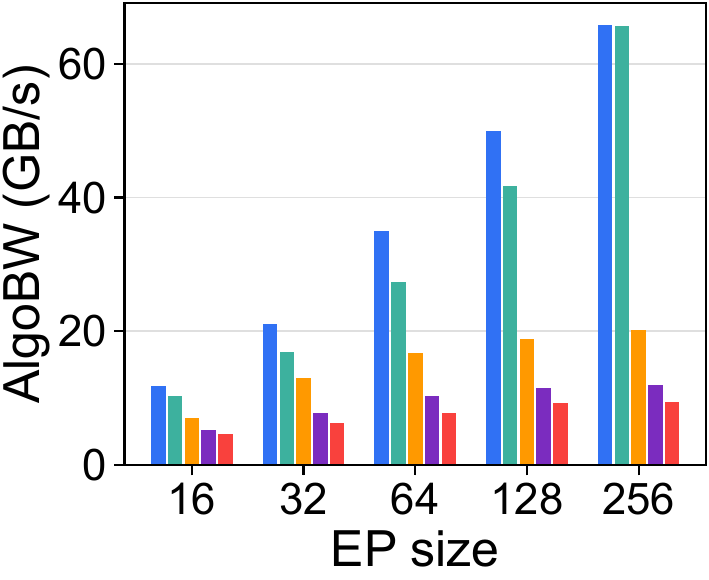}\label{fig:ep_scaling_dsv3}}%
    \subfloat[]{\includegraphics[width=0.48\linewidth]{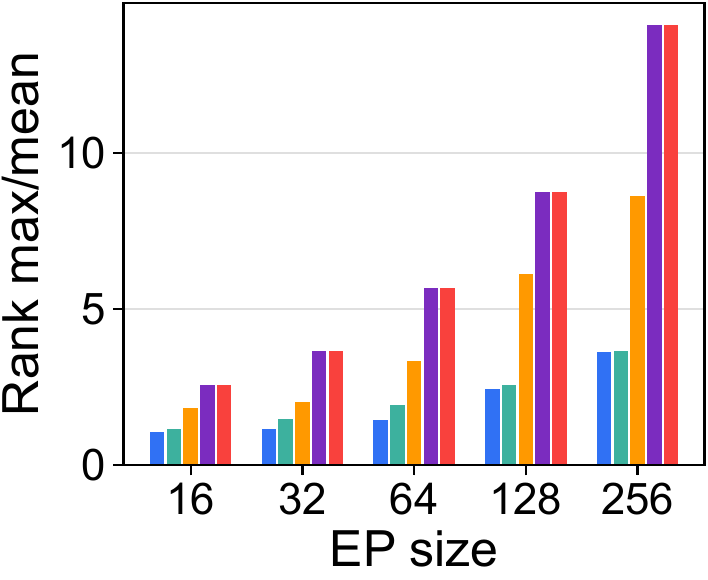}\label{fig:ep_scaling_rank_max_mean}}%
    \caption{[Simulation] (a) AlgoBW and (b) rank max/mean with varying EP scale for \dsshort.}
    \label{fig:ep_scaling}
\end{figure}

\para{Varying EP scale.}
Fig.~\ref{fig:ep_scaling} evaluates AlgoBW and rank max/mean as EP increases from 16 to 256. We first focus on EP16--64, where \name consistently outperforms MoonEP and its AlgoBW gain increases from 13.2\% at EP16 to 28.1\% at EP64. As EP spans more servers, MoonEP's intra-server rebalancing leaves increasing residual server-level imbalance, whereas \name uses cross-server rebalancing to reduce the resulting compute tail. The growing advantage over this range shows that \name remains effective as expert execution spans more servers.

At the larger scales in the same figure, \name outperforms MoonEP by 19.6\% at EP128, while the two methods nearly converge at EP256. Their rank max/mean values at EP256 are also similar, 3.64 for \name and 3.67 for MoonEP, indicating limited additional benefit from cross-server rebalancing. Meanwhile, token Dispatch consumes a larger share of the cross-server communication budget, leaving less room for expert-state movement. \name therefore admits fewer useful cross-server replicas as this opportunity shrinks, remaining comparable to MoonEP without introducing unnecessary communication overhead.

\para{Rank balance.}
Fig.~\ref{fig:ep_scaling_rank_max_mean} shows rank max/mean across EP scales. \name maintains the lowest imbalance, reaching 1.45 at EP64 versus 1.94 for MoonEP, and removing 51.9\% of MoonEP’s excess imbalance above one. This result confirms that cross-server rebalancing reduces the server-level imbalance left by intra-server rebalancing.

\subsection{Network Dynamics}\label{sec:contention}

We introduce transient background traffic that reduces the available cross-server bandwidth from 200~Gbps to 40~Gbps during selected layers. The bursts occur at layers 10--19 and 35--49 for both models, with an additional burst at layers 70--79 for \qwenshort.

\begin{figure}[t]
    \centering
    \includegraphics[width=\linewidth]{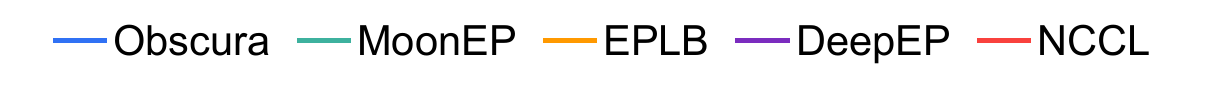}

    \subfloat[]{\includegraphics[width=0.48\linewidth]{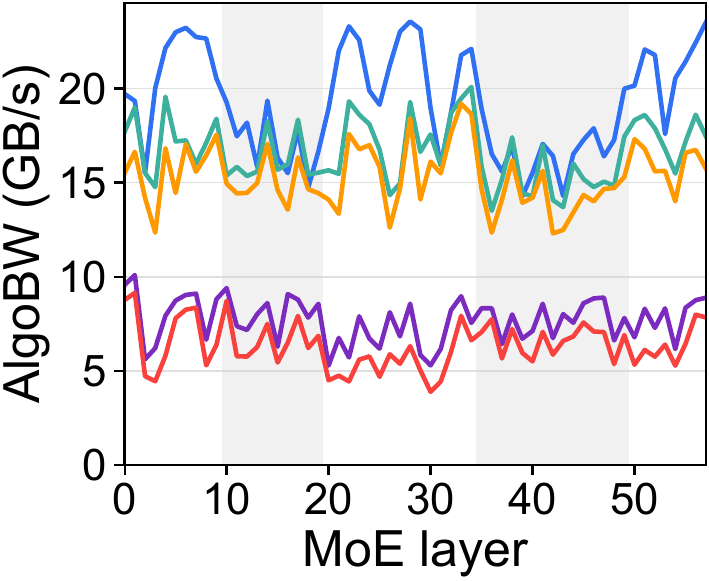}\label{fig:burst_dsv3}}%
    \subfloat[]{\includegraphics[width=0.48\linewidth]{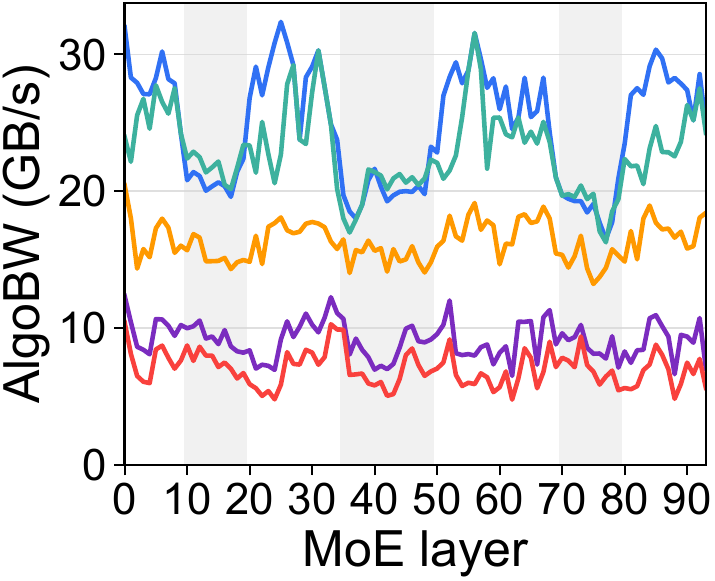}\label{fig:burst_qwen3}}%
    \caption{[Simulation] Per-layer AlgoBW with bursty background traffic for (a) \dsshort and (b) \qwenshort. Shaded regions mark bandwidth bursts.}
    \label{fig:burst}
\end{figure}

\para{During bandwidth bursts.}
Fig.~\ref{fig:burst} shows per-layer AlgoBW under transient background traffic. During the bursts, \name retains gains of 6.0--9.7\% over MoonEP for \dsshort, while the two methods perform similarly for \qwenshort. The reduced transfer rate lowers the communication budget, causing \name to limit cross-server rebalancing while retaining intra-server rebalancing.

\para{After bandwidth recovery.}
After each burst, Fig.~\ref{fig:burst} shows that \name's advantage over MoonEP widens again. As bandwidth recovers, the larger communication budget admits more cross-server rebalancing, allowing \name to further reduce server-level imbalance. Across the complete sequences, \name improves AlgoBW over MoonEP by 15.7\% for \dsshort and 7.8\% for \qwenshort.

\subsection{Simulation Validation}\label{sec:validation}

\begin{figure}[t]
    \centering
    \includegraphics[width=0.42\linewidth]{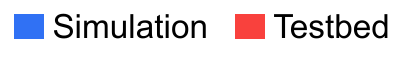}\par
    \subfloat[]{\includegraphics[width=0.48\linewidth]{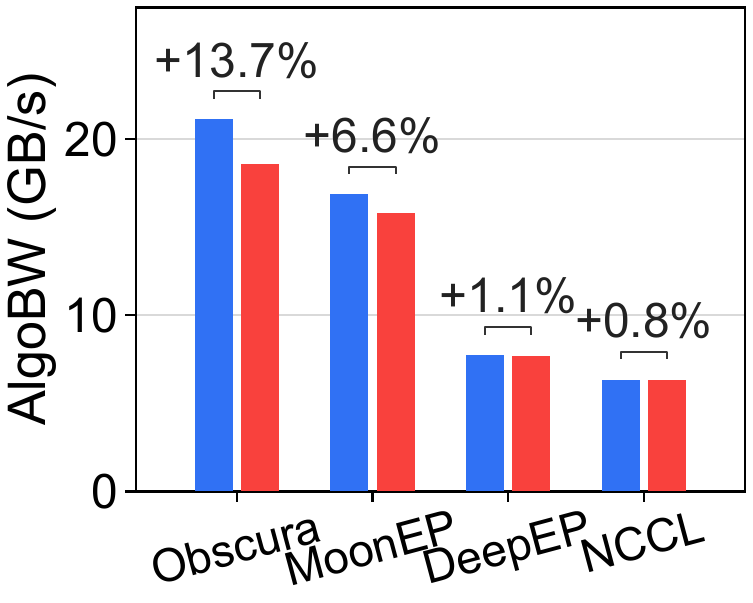}\label{fig:testbed_validation_ds}}\hfill
    \subfloat[]{\includegraphics[width=0.48\linewidth]{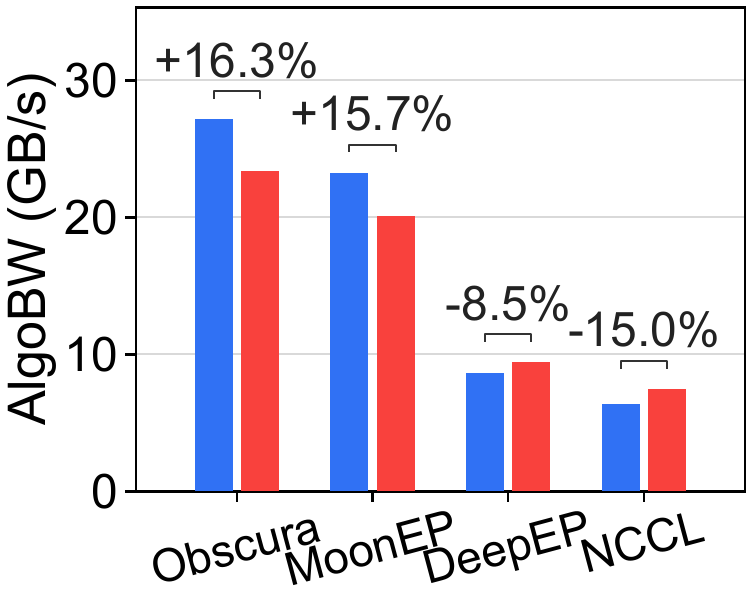}\label{fig:testbed_validation_qwen}}
    \caption{Simulation and testbed AlgoBW at EP32 for (a) \dsshort and (b) \qwenshort.}
    \label{fig:testbed_validation}
\end{figure}

Fig.~\ref{fig:testbed_validation} compares simulation and testbed AlgoBW at EP32. Despite their different measurement scopes, both preserve the same method ordering across the two workloads, with absolute AlgoBW differing by at most 16.3\%. This consistency supports the relative performance trends observed throughout the simulation study.

\section{Related Work}\label{sec:related}

\para{Communication-computation overlap.}
Prior systems overlap MoE communication and computation through pipelining, task or graph scheduling, and fine-grained execution~\cite{tutel,lina,pipemoe,schemoe,lancet,swiftep,comet_mlsys,ccfuser,flashmoe}. Communication schedulers consider topology, chunk placement, heterogeneous links, flow priorities, GPU interference, and runtime feedback~\cite{heteccl,resccl,crux,taccl,autoccl,bytescheduler,xu2026gsched,syccl,te_ccl,tictac,sincronia}, while disaggregated execution and prefetching overlap expert processing or state movement with computation~\cite{megascale_infer,disagmoe,janus,moe_lightning}. \name uses observed communication bubbles as explicit budgets for cross-server rebalancing and the resulting state transfers.

\para{Expert rebalancing.}
Prior work adapts expert placement and execution through dynamic placement, communication-aware deployment, hot-expert shadowing, state reorganization, and replication~\cite{hetermoe,fastermoe,flexmoe,janus,li2026optimizing,foremoe,symi,laer_moe,eplb,feplb,moonep,ultraep,taot,balancemoe}. These designs span load-based, intra-server, and larger placement domains, with different serving, prefill, and decode constraints~\cite{craft,epic,freebalance,meta_sigcomm26,servegen}. BalanceMoE~\cite{balancemoe} accounts for expert-transfer cost, while TAOT~\cite{taot} jointly considers load balance and topology-dependent replica-movement cost. \name instead derives per-rank communication budgets from observed overlap and admits cross-server replicas only when both token and expert-state traffic fit these budgets.

\para{MoE communication.}
Prior systems optimize MoE communication through hierarchical execution, sparse kernels, specialized dispatch, traffic balancing, and topology-, locality-, or communication-aware token movement~\cite{deepspeed-moe,tutel,megablocks,deepep,fast,ubep,alibaba_hpn,xu2026rails,ta_moe,mixnet,netmoe,lshmoe,hetumoe,hu2024characterization}. Other systems co-design communication with parallel execution~\cite{megascale_moe,megascale,topoopt,alpa,dualpath}. These techniques are complementary to \name, which uses runtime feedback to redistribute expert computation across servers.
\section{Conclusion}\label{sec:conclusion}

We presented \name, a feedback-driven runtime that reduces the server-level compute tail in MoE execution through cross-server expert replication. \name uses communication bubbles exposed by pipelined execution to derive communication budgets, redistribute expert computation, and keep the added communication hidden behind computation. More broadly, our results show that communication bubbles can be used not only to hide required communication, but also to reshape where computation executes, suggesting a broader direction for jointly optimizing computation and communication in distributed AI systems.

\appendix

This appendix provides additional algorithmic and CUDA implementation details for the \emph{Budget Prober}, \emph{Replica Planner}, and \emph{Expert Scheduler} in \name's per-layer control loop. Equation numbers in the algorithms refer to the main paper.

\subsection{Budget Prober}
\label{app:prober}

\para{Algorithm.}
Alg.~\ref{alg:probe_budgets} processes the Attention and Expert GEMM computation--communication pairs separately. For each pair, it takes the longest computation duration across ranks and combines it with each rank's observed communication rate and the overlap factor $\rho$ to derive the next layer's send and receive communication budgets. The computation duration is shared across ranks, while the resulting budgets remain rank- and direction-specific.

\para{Implementation.}
The \emph{Budget Prober} first validates the execution feedback before deriving communication budgets. Each rank reads its local send counters and the corresponding receive traffic, then checks the measured durations, generation, and completion of both tasks in the computation--communication pair. Weight bytes and timing form a valid measurement when present. If any check fails, the feedback is rejected before cross-server rebalancing is considered.

\para{Budget derivation.}
The budget update accounts for whether communication finishes before or after its paired computation. One thread finds the longest computation duration, adjusts the expert duration according to the current routing load, and derives a conservative weight rate when local history is unavailable. Each rank then updates its communication budget using its observed weight traffic and rate, bounded by the configured path rate and clamped to a nonnegative value. The resulting budgets remain in shared memory for the \emph{Replica Planner}.

\subsection{Replica Planner}
\label{app:control}

\para{Algorithm.}
Alg.~\ref{alg:plan_replicas} first initializes the original expert placement and accounts for mandatory token Dispatch. It then performs two-stage rebalancing: first across servers, and then among ranks within each server. At each stage, the \emph{Replica Planner} selects heavily and lightly loaded locations and considers route redirections that reduce the maximum padded load. A cross-server change is accepted only when both the redirected token traffic and required expert state fit within the available communication budgets; intra-server changes follow the local placement constraints. Accepted changes update the replica placement, route counts, and corresponding loads. Only cross-server route redirections consume the communication budget. For $R$ GPUs and at most $K$ cross-server candidates, the planner requires $O(R^2+KR)$ in time and $O(R^2+K)$ in space. With bounded $K$, this gives $O(R^2)$ complexity, which is identical to MoonEP.

\para{Implementation.}
The \emph{Replica Planner} selects candidates through two levels of on-chip reduction. Each thread scores one expert from its routing load and the routes already assigned to the destination. Warp-level reduction first selects local candidates, and the first warp then selects the final candidate through shared memory. After a route redirection is accepted, one thread updates the route quotas, replica state, and server loads before the next iteration. If the selected server pair cannot accommodate the required replica within the remaining communication budgets, the planner considers other server pairs. This keeps candidate selection within the CUDA block without constructing or sorting a global candidate list.

\begin{algorithm}[!t]
  \small
  \caption{\textsc{ProbeBudgets}}
  \label{alg:probe_budgets}
  \begingroup
    \begin{algorithmic}[1]
      \Require
        \Statex $C_r,T_r,B_r$: compute time, comm. time, and bytes at rank $r$;
        \Statex $\rho$: overlap factor.
      \Ensure
        \Statex $B'_r$: next-layer TX/RX budget for rank $r$.
      \ForAll{pair kind $k$}
        \Cmt{Attention-overlap and Expert-GEMM-overlap pairs}
        \State $C \leftarrow \max_r C_r$ (Eq.~1)
        \ForAll{rank $r$, direction $\in \{\mathrm{TX}, \mathrm{RX}\}$}
          \State $B_r' \leftarrow \rho C \cdot B_r / T_r$ (Eq.~2)
        \EndFor
      \EndFor
      \State \Return $B_r'$
    \end{algorithmic}
  \endgroup
\end{algorithm}

\begin{algorithm}[!t]
  \small
  \caption{\textsc{PlanReplica}}
  \label{alg:plan_replicas}
  \begingroup
    \begin{algorithmic}[1]
      \Require
        \Statex $\pi$: default placement; \quad $\{x_e\}$: route tokens of expert $e$;
        \Statex $B'$: all ranks' budgets from \textsc{ProbeBudgets}.
      \Ensure
        \Statex $\pi'$: candidate placement; \quad $\{x_{e'}\}$: routes over its instances;
        \Statex $B$: TX/RX budgets net of token traffic.
      \State $\pi' \leftarrow \pi$
      \Cmt{$h$: each expert's home location; absent instances have zero routes}
      \State $x[e,h] \leftarrow x_e$, \ $\forall e$
      \State $B \leftarrow B'$ less mandatory Dispatch bytes
      \Cmt{first across servers, then within each server}
      \For{domain in [all servers, each server]}
        \Cmt{$L[z]$: current padded Expert-GEMM load of location $z$}
        \State $L[z] \leftarrow \mathrm{Load}(z,\pi',\{x_{e'}\})$, \ $\forall z\in\mathrm{domain}$
        \While{\textbf{true}}
          \State $a \leftarrow \arg\max_a L[a]$
          \State $b \leftarrow \arg\min_b L[b]$
          \If{$L[a] \leq L[b]$}
            \State \textbf{break}
          \EndIf
          \State $\mathit{moved} \leftarrow \textbf{false}$
          \ForAll{expert $e$ on $a$, in decreasing load reduction}
            \State $\Delta \leftarrow \min\big(x[e,a],\, (L[a]-L[b])/2\big)$
            \Cmt{$\delta B$: added token TX/RX bytes; zero for intra-server, excluding weights}
            \If{$\Delta>0$ \textbf{and} $B-\delta B\succeq 0$}
              \State $\pi' \leftarrow \pi' \cup \{(e,b)\}$
              \State $x[e,a] \leftarrow x[e,a] - \Delta$
              \State $x[e,b] \leftarrow x[e,b] + \Delta$
              % \Cmt{$L$ follows the updated placement and route counts}
              \State $\mathit{moved} \leftarrow \textbf{true}$
              \If{cross-server}
                \State $B \leftarrow B - \delta B$
              \EndIf
            \EndIf
          \EndFor
          \If{$\mathit{moved}=\textbf{false}$}
            \State \textbf{break}
          \EndIf
        \EndWhile
      \EndFor
      \State \Return $\pi'$, $\{x_{e'}\}$, $B$
    \end{algorithmic}
  \endgroup
\end{algorithm}

\para{Route materialization.}
The planner outputs the expert slots, padded row bases, and route quotas needed for execution. A subsequent kernel maps each original top-$k$ route to its execution rank and grouped-GEMM row using prefix sums over these quotas. Routes assigned to the same destination rank are then merged into one Dispatch entry per token and rank. The same route placement therefore drives both token Dispatch and Expert GEMM.

\subsection{Expert Scheduler}
\label{app:runtime}

\begin{algorithm}[!t]
  \small
  \caption{\textsc{ScheduleChunks}}
  \label{alg:schedule_chunks}
  \begingroup
    \begin{algorithmic}[1]
      \Require
        \Statex $\pi'$, $\{x_{e'}\}$: placement and routes from \textsc{PlanReplica};
        \Statex $B$: all ranks' TX/RX budgets net of token traffic;
        \Statex $W$: expert-state bytes; \quad $c$: chunk size in bytes.
      \Ensure
        \Statex $P$: committed (replica, chunk, source, destination) tuples.
      \State $P \leftarrow \emptyset$
      \Cmt{$u,v$: source/destination ranks; $L[u,v]$: assigned rail bytes}
      \State $L[u,v] \leftarrow 0$, \ $\forall (u,v)$
      \ForAll{cross-server replica $e'$, in admission order}
        \Cmt{rails join the home and destination servers of $e'$}
        \Cmt{admissible: the complete expert state fits the remaining budgets}
        \If{admissible}
          \ForAll{$i = 1, \dots, \lceil W/c \rceil$}
            \Cmt{feasible: both endpoint balances cover the current chunk}
            \State $(u,v) \leftarrow \underset{(u,v)\ \mathrm{feasible}}{\arg\min}\ L[u,v]$
            \State $P \leftarrow P \cup \{(e', i, u, v)\}$
            \State $L[u,v] \leftarrow L[u,v] + c$
            \State $B[u].\mathrm{TX} \leftarrow B[u].\mathrm{TX} - c$
            \State $B[v].\mathrm{RX} \leftarrow B[v].\mathrm{RX} - c$
          \EndFor
        \EndIf
      \EndFor
      \Cmt{the joint plan is executed by the assigned source ranks}
      \State \Return $P$
    \end{algorithmic}
  \endgroup
\end{algorithm}

\para{Algorithm.}
Alg.~\ref{alg:schedule_chunks} schedules the expert-state transfers selected by the \emph{Replica Planner}. It visits cross-server replicas in admission order and first checks whether the complete expert state fits within the remaining send and receive communication budgets. For an admissible replica, the expert state is divided into fixed-size chunks, and each chunk is assigned to a feasible communication path with available budget at both endpoints. The selected path is charged immediately, so all replicas share the same remaining budgets. If the complete expert state cannot be scheduled, the replica is deferred and its routes return to the original expert instance. With a fixed number of paths between each server pair, scheduling $N$ candidate chunks requires $O(N)$ work.

\para{Implementation.}
The \emph{Expert Scheduler} tests a complete expert transfer before committing it. Shared trial counters include communication already assigned to earlier replicas, and each path is limited by the smaller of its remaining send and receive budgets. Expert states are scheduled in \uKB{256} chunks. Full chunks are assigned to the feasible path with the fewest bytes already assigned, while the final partial chunk is placed without consuming capacity needed by the full chunks.

\para{Transactional commit.}
The remaining chunks are assigned according to the current path utilization and existing reservations. Each tentative assignment updates both endpoint counters, but these changes remain local until all chunks of the expert state have been successfully placed. Only then are the replica and its transfer plan committed; otherwise, the previous communication budgets remain unchanged. The resulting transfer plan is passed to Dispatch, which gathers and sends the selected expert-state chunks over the assigned paths.

\begin{table}[!t]
\centering
\caption{htsim settings.}
\label{tab:htsim_settings}
\begin{small}
\begin{tabular}{|>{\centering\arraybackslash}m{0.26\linewidth}|>{\centering\arraybackslash}m{0.61\linewidth}|}
\hline
\multicolumn{1}{|>{\centering\arraybackslash}m{0.26\linewidth}|}{\textbf{Setting}} &
\multicolumn{1}{>{\centering\arraybackslash}m{0.61\linewidth}|}{\textbf{Parameters}} \\ \hline

Topology &
Rail-optimized, 8 GPUs / server, with 1:1 oversubscription. \\ \hline

Link rates &
\uGBps{900} per GPU intra-server; \uGbps{200} per direction inter-server. \\ \hline

Latency &
\uns{100} per scale-out link, \uns{20} per switch, and \uns{50} for local
one-way path. \\ \hline

Packet and queue &
    \uB{4150} MTU and 128 packet queue capacity, \uB{531200} per directed link. \\ \hline

Routing &
UEC with ECMP routing. \\ \hline

Congestion control &
Sender-only NSCC with ECN enabled and 20\%/80\% BDP low/high
thresholds. \\ \hline

\end{tabular}
\end{small}
\end{table}

\subsection{htsim Configuration}\label{sec:apdx_htsim}

Table~\ref{tab:htsim_settings} summarizes the default htsim settings. The
rail-optimized topology uses direct server-local paths and selects the
scale-out path according to the source and destination rails. Unless otherwise
stated, experiments use the listed configuration. These settings jointly
determine each network task's path, transmission delay, queueing behavior, and
congestion response. Link load is sampled every 100~$\mu$s. Network 
burst studies inject background traffic at layer boundaries.

\para{Stream modeling.}
We extend htsim to model the two-microbatch pipeline used by \name. Attention
and Expert GEMM are represented as compute tasks, while Dispatch, Combine, and
expert-state movement are represented as packet-level network tasks. The
workload generator builds a task graph and lowers per-rank
compute/communication order and cross-stream dependencies into predecessor
barriers, so htsim need not model streams directly. A barrier is a completion
event rather than a time stage; independent tasks therefore remain separate.
htsim releases each task after its dependencies complete, allowing adjacent
microbatches to overlap while requiring each Expert GEMM to await its own
Dispatch and each next-layer Attention to await the same microbatch's Combine.

\para{Probe feedback.}
In htsim, \name uses a simulator-side control plane that receives observations
and generates the next layer of DAG. Its wall-clock overhead is excluded from
simulated time, unlike runtime overhead measured on hardware. After the
Weight+Dispatch events of layer $l$ complete, the control plane receives the
per-rank computation and communication measurements, derives the next-layer
directional budget $B'_r$ for each computation--communication pair, and appends
layer $l+1$. Thus, feedback from one layer changes the next layer's placement,
routing, and transfer events while preserving the simulated clock and
in-flight network state.


\end{document}